\documentclass[10pt,conference]{IEEEtran}
\usepackage{cite}
\usepackage{amsmath,amssymb,amsfonts}
\usepackage{algorithmic}
\usepackage{graphicx}
\usepackage{textcomp}
\usepackage{xcolor}
\usepackage[hyphens]{url}
\usepackage{fancyhdr}
\usepackage{booktabs}
\usepackage{tikz}
\usepackage[caption=false,font=footnotesize]{subfig}
\usepackage{hyperref}
\usepackage{hyperxmp}
\usepackage{soul}
\usepackage{multirow}
\usepackage[ruled,vlined]{algorithm2e}
\usepackage{comment}
\begin{document}
\pdfpagewidth=8.5in
\pdfpageheight=11in
\newcommand{\hpcayear}{2027}

\newcommand{\hpcasubmissionnumber}{NaN}
\title{NOVA Nonlinearity Optimization Via Adaptation}

\newcommand{\hpcapubid}{0000--0000/00\$00.00}
\newcommand\hpcaauthors{First Author$\dagger$ and Second Author$\ddagger$}
\newcommand\hpcaaffiliation{First Affiliation$\dagger$, Second Affiliation$\ddagger$}
\newcommand\hpcaemail{Email(s)}

\author{
    \IEEEauthorblockN{Nezam Rohbani\textsuperscript{1,3}, Mohammad Parsa Abedi\textsuperscript{2}, Paria Darbani\textsuperscript{3}, Pejman Lotfi-Kamran\textsuperscript{3}, \\Adrian Cristal Kestelman\textsuperscript{1}, and Osman Unsal\textsuperscript{1}}
    \IEEEauthorblockA{
        \textsuperscript{1}Barcelona Supercomputing Center, Spain\\
        \textsuperscript{2}Department of Computer Engineering, Sharif University of Technology, Iran\\
        \textsuperscript{3}Institute for Research in Fundamental Sciences (IPM), Iran\\
        \{nrohbani, osman.unsal, adrian.cristal\}@bsc.es\hspace{1em}mohammad.abedi21@sharif.edu\hspace{1em}\{pdarbani, plotfi\}@ipm.ir
    }
    \vspace{-5mm}
}
\fancypagestyle{camerareadyfirstpage}{%
  \fancyhead{}
  \renewcommand{\headrulewidth}{0pt}
  \fancyhead[C]{
    \ifdefined\aeopen
    \parbox[][12mm][t]{13.5cm}{\hpcayear{} IEEE International Symposium on High-Performance Computer Architecture (HPCA)}    
    \else
      \ifdefined\aereviewed
      \parbox[][12mm][t]{13.5cm}{\hpcayear{} IEEE International Symposium on High-Performance Computer Architecture (HPCA)}
      \else
      \ifdefined\aereproduced
      \parbox[][12mm][t]{13.5cm}{\hpcayear{} IEEE International Symposium on High-Performance Computer Architecture (HPCA)}
      \else
      \parbox[][0mm][t]{13.5cm}{\hpcayear{} IEEE International Symposium on High-Performance Computer Architecture (HPCA)}
    \fi 
    \fi 
    \fi 
    \ifdefined\aeopen 
      \includegraphics[width=12mm,height=12mm]{ae-badges/open-research-objects.pdf}
    \fi 
    \ifdefined\aereviewed
      \includegraphics[width=12mm,height=12mm]{ae-badges/research-objects-reviewed.pdf}
    \fi 
    \ifdefined\aereproduced
      \includegraphics[width=12mm,height=12mm]{ae-badges/results-reproduced.pdf}
    \fi
  }
  \fancyfoot[C]{}
}
\fancyhead{}
\renewcommand{\headrulewidth}{0pt}

\maketitle

\ifdefined\hpcacameraready 
  \thispagestyle{camerareadyfirstpage}
  \pagestyle{empty}
\else
  \thispagestyle{plain}
  \pagestyle{plain}
\fi

\newcommand{\hpcaheight}{0mm}
\ifdefined\eaopen
\renewcommand{\hpcaheight}{12mm}
\fi

\begin{abstract}
Analog in-memory computing (IMC) has emerged as a promising approach for energy-efficient deep neural network inference by alleviating the cost of data movement. In particular, analog IMC platforms can execute multiply-accumulate (MAC) operations at femtojoule-scale energy, offering orders-of-magnitude higher energy efficiency than conventional GPU-based accelerators. Despite this advantage, analog IMC suffers from inherent hardware nonidealities, especially systematic nonlinear behavior, which can lead to substantial accuracy loss during inference. 
In this work, we present \textit{NOVA} (Nonlinearity Optimization Via Adaptation), a hardware-aware adaptation framework that aligns pretrained neural networks with the nonideal computation characteristics of analog IMC hardware. NOVA first models accelerator-specific nonlinear MAC behavior and then incorporates this model into a lightweight, selective fine-tuning procedure applied only to the most sensitive layers. This strategy enables effective adaptation to hardware-induced nonlinearity while incurring no additional cost at inference time. We further propose architectural enhancements that shorten the adaptation process, reducing fine-tuning time by up to 23.4\% on average. NOVA is broadly applicable to analog IMC accelerators that exhibit nonlinear MAC responses.
Experimental results on ResNet32, MobileNetV2, LeNet5, and Vision Transformer (ViT) show that NOVA improves Top-1 accuracy by up to 26.27\% compared with conventional fine-tuning and surpasses prior hardware-aware adaptation methods by 4.17\% on average.

\end{abstract}

\section{Introduction}\label{SEC:INTRO}

The rapid growth in the computational complexity of deep neural networks (DNNs), particularly modern architectures such as Transformers, has intensified the limitations of the conventional von Neumann model. In these systems, the repeated transfer of data between memory and compute units dominates both energy consumption and execution time, creating a major obstacle to scalable and efficient inference~\cite{Nature2015memory,Nature2025,ICCAD2023}.

In-memory computing (IMC) has been widely explored as a promising alternative that mitigates this bottleneck by moving computation into the memory array itself, thereby reducing data movement overhead~\cite{Nature2023,sebastian2020memory,Nature2025,zuo2025precise,ISSCC2021,78SRAM-based,ambrogio2018equivalent,isaac}. Among IMC approaches, analog in-memory computing (AIMC) is especially attractive because it exploits device-level physics to execute multiply-accumulate (MAC) operations with extremely high energy efficiency. Prior studies have shown that AIMC can provide roughly $10^2$--$10^3\times$ energy gains, together with substantially higher throughput, relative to conventional digital accelerators and GPU platforms~\cite{ICCAD2023,zuo2025precise}.

AIMC systems have been implemented across a broad set of memory technologies, with each design realizing MAC operations through different circuit mechanisms. Architectures based on nonvolatile memories (NVMs), such as RRAM, PCM, STT-MRAM, FeRAM, and CBRAM~\cite{kim2015technology,francois2019demonstration,zahoor2020resistive,aga2016retention}, typically represent synaptic weights as programmable conductance states. Input activations are applied as voltages, and accumulation arises naturally from current summation on shared bitlines according to Kirchhoff's Current Law (KCL)~\cite{yu2025full,singh2025design,Nature2023,TCAD2021,SA2024,ISLPED2019Baseline}. By contrast, DRAM- and eDRAM-based AIMC accelerators often rely on charge-domain behavior, concurrent cell activation, or configurable sensing structures to realize analog MAC functionality~\cite{10822871,ISSCC2021,eDRAMCIM2021,JETCAS2022,TCSII2022,JSSC2024,ICCAD2021}. Although these implementations differ in device technology and circuit style, they all rely on analog physical behavior inside the memory array to perform computation.

This reliance on analog computation also introduces a central challenge: nonlinear MAC behavior inherent to the underlying devices and peripheral circuits can significantly distort the intended computation and lead to severe inference accuracy loss~\cite{wu2026methods,sakemi2026harnessing,wu2026analog,TCAD2022,DAC2020geniex}. In our experiments, directly mapping ResNet32 onto IMC hardware reduces Top-1 accuracy from 82.28\% to 10.11\%, indicating that uncompensated analog nonidealities can nearly eliminate the model's predictive utility. A common source of this effect is the analog accumulation path itself. Many AIMC architectures employ an accumulation capacitor ($C_{\text{acc}}$) to integrate the currents generated by multiple multiplier cells and thus physically realize partial-sum accumulation~\cite{MAC-DO,ISLPED2019Baseline,ISSCC2021}. Unlike ideal digital MAC operations, this process is affected by nonlinear transistor characteristics, nonideal capacitor charging and discharging behavior, and saturation in current or voltage domains~\cite{ISSCC2021,DAC2023,TCAD2022,kim2023overview}. These errors are systematic rather than purely random, meaning that they perturb many MAC operations in a correlated manner and can accumulate across layers. As a result, they are often far more damaging than uncorrelated noise of similar magnitude, to which DNNs are generally more tolerant~\cite{ferianc2023navigating}.

Prior work has largely addressed these nonidealities by restricting computation to operating regimes where the hardware response is approximately linear. Representative approaches identify safer voltage or conductance ranges and then regularize model parameters or tune hardware settings so that computation remains within those regions~\cite{TCAD2022,jiang2025optimizing,Nature2023}. Although such methods can reduce distortion, they do not directly optimize the network with respect to the actual nonlinear MAC behavior of the target accelerator. Their effectiveness therefore becomes limited when the hardware operates beyond a narrow linear regime and exhibits input-dependent nonlinear responses. Rather than treating these nonlinearities solely as artifacts to suppress, we argue that they should be explicitly embedded into the training process so that the model can learn to compensate for the real computation performed by the hardware.

Motivated by this observation, we propose \textit{NOVA}, a hardware-aware adaptation framework that co-optimizes neural network parameters with the intrinsic nonlinear behavior of AIMC accelerators. The central idea is to replace the ideal MAC abstraction used in training with a hardware-aware nonlinear MAC model corresponding to the target accelerator. As a concrete case study, we focus on a DRAM/eDRAM-based AIMC platform, which exhibits stronger nonlinear effects than many NVM-based designs. We derive an analytical formulation for the nonlinear bitline response under quantized input--weight combinations using MOS device behavior and capacitor discharge dynamics, avoiding exhaustive HSPICE-based lookup-table (LUT) characterization. During adaptation, this formulation is inserted into the forward pass so that pretrained models observe the actual nonlinear computation induced by the hardware. To maintain stable optimization, the backward pass uses a linearized approximation of the same hardware-aware operation for gradient propagation. To the best of our knowledge, this is the first framework that explicitly incorporates nonlinear AIMC MAC behavior into both forward and backward phases of neural network training.

We validate NOVA on multiple neural network models and across different AIMC settings. On the semi-digital eDRAM accelerator of~\cite{ISLPED2019Baseline}, for example, NOVA improves ResNet32 accuracy from 14.45\% to 68.5\%, corresponding to a 4.74$\times$ gain. Across all evaluated settings, NOVA recovers up to 26.27\% Top-1 accuracy relative to baseline mappings and exceeds prior state-of-the-art methods by 4.17\% on average. Because NOVA is applicable to a wide class of IMC accelerators with nonlinear MAC behavior and introduces no additional inference-time overhead, it offers a practical path toward accurate and energy-efficient AIMC-based DNN deployment.

\section{Background and Motivation}
\label{Sec:PRE}
DNNs exhibit remarkable robustness to coarse-grained approximations, enabling aggressive precision reduction for efficient in-memory processing~\cite{yu2021any}. Extreme quantization down to 2 bits maintains high accuracy~\cite{yamamoto2021learnable,zhang2018lq}, while binary neural networks (BNNs) further reduce weights and activations to 1 bit~\cite{yuan2023comprehensive}. Quantization-aware training (QAT) mitigates low-precision degradation by constraining parameters to the target hardware grid~\cite{esser2019learned}. Recent studies show that QAT enables 2-bit representations with $<3\%$ accuracy loss while achieving $10\times$--$16\times$ reductions in memory footprint and computation cost versus FP32~\cite{chen2024efficientqat}.

\begin{figure}[t]
    \centering
    \footnotesize 
    \includegraphics[width=\linewidth]{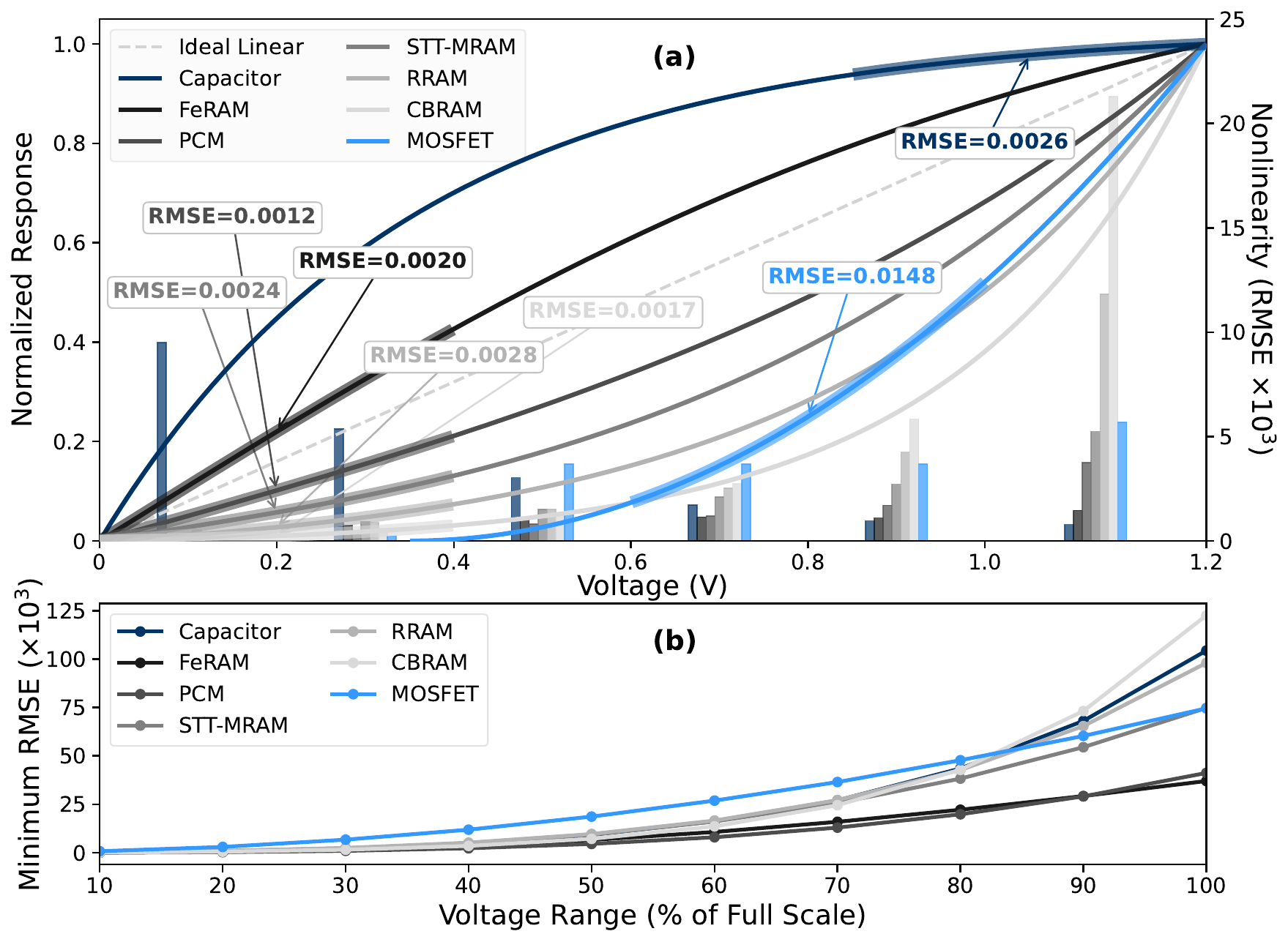}
    \caption{Nonlinear response and localized regional RMSE (plotted as bars on the secondary axis in 0.2\,V steps) for different IMC-compatible devices under varying operating voltages.}
    \vspace{-5mm}
    \label{NonlinearityOfDifferentDevices}
\end{figure}

Despite these advances, AIMC deployment introduces additional challenges due to intrinsic memory-device nonidealities. Unlike digital accelerators, AIMC relies on physical devices, including resistive memories, transistors, and capacitive elements, whose electrical responses deviate from linear models. These nonlinearities directly impact analog MAC accuracy. Fig.~\ref{NonlinearityOfDifferentDevices}(a) shows nonlinear responses of representative in-memory devices extracted from established device models~\cite{kim2015technology,francois2019demonstration,zahoor2020resistive,aga2016retention}.

For Spin-Transfer Torque Magnetic Random-Access Memory (STT-MRAM)~\cite{kim2015technology}, Ferroelectric Random-Access Memory (FeRAM)~\cite{francois2019demonstration}, Phase-Change Memory (PCM)~\cite{joshi2020accurate}, Resistive Random-Access Memory (RRAM)~\cite{zahoor2020resistive}, and Conductive-Bridge Random-Access Memory (CBRAM)~\cite{aga2016retention}, nonlinearity originates from voltage-dependent resistance modulation, whereas MOSFET and capacitive devices exhibit nonlinearities due to bias-dependent current variation and transient charging, respectively. Although their physical origins differ, all devices exhibit nonlinear transfer functions whose severity depends on operating conditions. Lower voltage ranges generally improve linearity in resistive devices; PCM achieves the lowest root mean square error (RMSE) of 0.0012 at 0.0--0.4 V, while the capacitor and transistor reach minimum RMSEs of 0.0026 (0.85--1.25 V) and 0.0148 (0.6--1.0 V), respectively. RMSE values for each 0.2 V interval are reported on the secondary y-axis. Fig.~\ref{NonlinearityOfDifferentDevices}(b) shows RMSE increases convexly with operating voltage range, indicating stronger nonlinearity near full-scale voltage. However, reducing the voltage swing decreases the noise margin and increases noise sensitivity.

While the underlying device physics differ across NVM- and DRAM-based AIMC, they all implement analog MAC operations with nonlinear transfer characteristics.

At the architecture level, these device imperfections propagate through AIMC accelerators and degrade DNN accuracy. Resistive AIMC architectures exploit conductance modulation in NVM crossbars, whereas DRAM/eDRAM-based designs rely on charge storage and voltage accumulation. In both architectures, device nonidealities affect weight representation, analog multiplication, accumulation, and sensing, introducing MAC errors that degrade quantized DNN accuracy. Accurate modeling and compensation of these effects are therefore essential for reliable AIMC deployment. Section~\ref{SEC:EXP} analyzes a representative in-memory architecture to identify the physical sources of these errors.

\subsection{Analog In-Memory Accelerators}
Analog in-memory computing can achieve up to $10^2$--$10^3\times$ higher energy efficiency~\cite{ICCAD2023} and throughput than digital accelerators~\cite{zuo2025precise,tsutsui2026verification,singh2025design,ambrogio2023analog,wan2022compute}. In this work, we focus on how intrinsic MAC nonlinearity in such architectures affects DNN accuracy.

\subsubsection{NVM-Based AIMC}
\begin{figure}[t]
    \centering
    \vspace{-3mm}
    \includegraphics[width=0.45\textwidth]{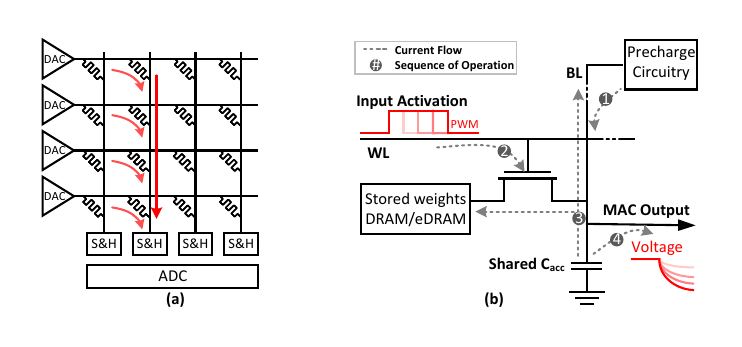}
    \vspace{-5mm}
    \caption{General architecture of resistive-memory-based MAC AIMC (a) and capacitor-charge-based MAC in DRAM/eDRAM-based AIMC (b).}
    \label{eDRAM-DRAMAIMC}
    \vspace{-5mm}
\end{figure}

A widely adopted approach for analog MAC in NVM-based AIMC exploits Kirchhoff’s Current Law (KCL)~\cite{ISLPED2019Baseline}, where synaptic weights are encoded as conductances ($G$) of resistive devices such as memristors, PCM, STT-MRAM, and RRAM~\cite{Nature2023,TCAD2021,SA2024,chi2016prime,wan2022compute}. Input activations are applied as analog voltages through wordlines, performing multiplication as $I_{ij}=V_i\cdot G_{ij}$, while the resulting bitline currents are accumulated according to KCL to generate analog partial sums~\cite{Nature2023,ISLPED2019Baseline}. The accumulated currents are subsequently sensed through current mirrors and digitized using analog-to-digital converters (ADCs). As illustrated in Fig.~\ref{eDRAM-DRAMAIMC}(a), although the bitline accumulation is ideally linear, the overall MAC operation exhibits nonlinear behavior due to the intrinsic nonlinear I--V characteristics of resistive devices, as well as additional nonlinearities introduced during current-to-voltage conversion and analog-to-digital conversion.

The effective precision is limited by the number of stable conductance levels supported by NVM devices (typically 2--16 states, corresponding to 1--4 bits per cell~\cite{kim2024unlocking}) and the resolution of peripheral ADC and digital-to-analog (DAC) circuits. While multiplication and accumulation are approximately linear within the small-signal region, practical nonlinearities arise from device response, IR-drop, device variability, current/voltage saturation~\cite{Nature2023,lepri2022modeling,9091094}, and the nonlinear current--voltage characteristics of access transistors connected in series with memory devices.
\subsubsection{DRAM/eDRAM-Based AIMC}
DRAM and eDRAM technologies offer several advantages for AIMC: maturity, high endurance ($>\!\!10^{18}$ write cycles), and excellent scalability. Recent works have proposed multiple strategies to map MAC operations onto DRAM/eDRAM primitives. Depending on the design, the stored charge in the cell capacitor~\cite{ISSCC2021,eDRAMCIM2021}, the number of simultaneously activated cells~\cite{JETCAS2022,TCSII2022}, or the programmable gain of local sense-amplifier structures~\cite{JSSC2024,ICCAD2021} encode synaptic weights. Input activations are typically provided as modulated voltages~\cite{TCSI2020,ISLPED2019Baseline} or through time-domain pulse-width modulation (PWM)~\cite{DAC2023}. In PWM-based analog DRAM/eDRAM (Fig.~\ref{eDRAM-DRAMAIMC}~(b)), the sequence of operations is explicitly annotated by (1)–(4). The shared accumulation capacitor $C_{\text{acc}}$ is first precharged to VDD (1). The input activation then modulates the ON-duration of the access transistor (2), thereby controlling the amount of discharge transferred during each multiplication. Charge contributions from multiple cells are integrated onto a shared $C_{\text{acc}}$ (3). The resulting voltage across $C_{\text{acc}}$ represents the analog MAC output (4), which can be subsequently quantized or forwarded to the next stage.

While DRAM/eDRAM-based AIMC architectures provide higher robustness than NVM-based approaches, they still suffer from the cumulative nonlinear effects of both MOSFETs and charge-based capacitive computation. The access transistor exhibits a nonlinear dependence of its drive current on the gate-to-source and drain-to-source voltages, leading to signal-dependent gain variation. Moreover, the charge accumulation and discharge behavior of the capacitor deviates from ideal linearity, particularly under large voltage swings (see Fig.~\ref{NonlinearityOfDifferentDevices}). Accurately modeling and compensating for these systematic nonlinearities is therefore essential to achieve reliable computation in DRAM/eDRAM-based AIMC accelerators. Accordingly, this work uses DRAM/eDRAM-based AIMC as a representative case study to develop and evaluate the proposed hardware-aware optimization technique.

\subsection{Nonidealities in AIMC}
\label{NonidealitiesinAIMC}
AIMC nonidealities fall into two major categories: \textit{stochastic} and \textit{systematic}.

\textbf{Stochastic nonidealities} arise from random physical variations inherent in fabrication and operation, manifesting as unpredictable fluctuations in intermediate computations that degrade inference accuracy~\cite{DAC2020geniex,DAC2020overview}. Key contributors include cycle-to-cycle variation~\cite{Nature2023}, device-to-device variation~\cite{NeuroSim2020}, temporal drift~\cite{TCAD2021,FN2021}, and limited dynamic range~\cite{TCSI2020}. A common mitigation strategy injects random noise into weights or activations during training~\cite{TCAD2022,JESTCS2022,ferianc2023navigating}, exploiting DNNs' inherent tolerance to uncorrelated noise~\cite{survey2022}.

\textbf{Systematic nonidealities} are deterministic, repeatable errors from process variations, transistor mismatch, parasitic effects, and hardware design~\cite{mannocci2026achieving,kneip2021impact,sakemi2025analog,Nature2023,wu2026methods}. Unlike random noise, systematic errors affect all operations in a correlated manner, causing cumulative output shifts that propagate across layers and significantly degrade accuracy.

\begin{figure}[t]
\vspace{0mm}
\includegraphics[width=0.45\textwidth]{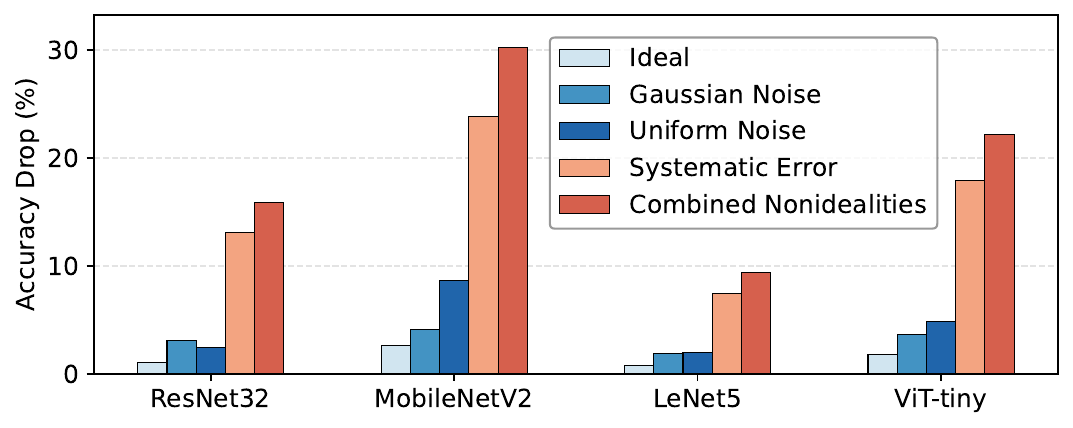}
\centering
\vspace{-2mm}
\caption{Accuracy degradation under analog execution across evaluated models, highlighting the distinct impact of systematic nonidealities versus stochastic variations.}
\vspace{-2mm}
\label{AccuracyDrop_NoiseTypes}
\end {figure}

Fig.~\ref{AccuracyDrop_NoiseTypes} evaluates these effects by modeling stochastic variations (Gaussian/uniform noise) and systematic errors as deterministic MAC distortions across ResNet32 (CIFAR-10), MobileNetV2 (ImageNet), LeNet5 (MNIST), and ViT-tiny (CIFAR-10). Systematic errors introduce correlated deviations, causing larger degradation than stochastic noise. The combined model captures both systematic errors and averaged stochastic effects. Additional accuracy loss arises from ADC/DAC limitations, quantization, and analog approximation errors even under ideal computation.

Dominant systematic nonlinearities in analog DRAM/eDRAM accelerators arise from $I_{\mathrm{D}}$–$V_{\mathrm{GS}}$ nonlinearity, nonlinear capacitor charge/discharge, and voltage/current saturation. We detail these below.
\begin{figure}[t]
\vspace{-2mm}
\includegraphics[width=0.45\textwidth]
{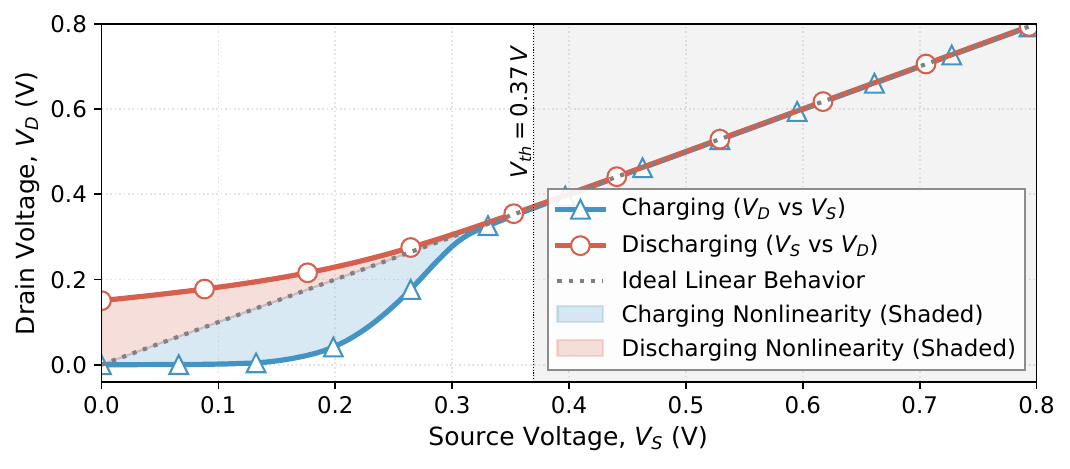}
\centering
\vspace{-2mm}
\caption{Voltage transfer characteristics of the pMOS transistor during charging and discharging, contrasted with the ideal linear response.}
\label{WriteNonlinearity}
\centering
\vspace{-5mm}
\end{figure}
\subsubsection{$I_{\mathrm{D}}$–$V_{\mathrm{GS}}$ Dependency}

Many prior works represent weights by MOSFET drive current ($I_{\mathrm{D}}$) in linear or saturation regimes~\cite{isaac,puma2019,Nature2023,TCAD2022,MAC-DO,tsutsui2026verification,filippeschi2026hardware,sakemi2025analog}. In the linear regime ($V_{\mathrm{DS}\!}<\!V_{\mathrm{GS}}\!-\!V_{\mathrm{th}}$), the drain current is:
\begin{equation}
I_D =
\mu C_{\mathrm{ox}} \frac{W}{L}
\left[
(V_{GS}-V_{th})V_{DS}
-\frac{V_{DS}^2}{2}
\right]
(1+\lambda V_{DS})
\label{eq:Id_linear}
\end{equation}
and in saturation ($V_{\mathrm{DS}\!}\ge\!V_{\mathrm{GS}}\!-\!V_{\mathrm{th}}$):
\begin{equation}
I_D =
\frac{1}{2}
\mu C_{\mathrm{ox}} \frac{W}{L}
(V_{GS}-V_{th})^2
(1+\lambda V_{DS})
\label{eq:Id_sat}
\end{equation}
where $\mu$, $C_\mathrm{ox}$, $W$, and $L$ are mobility, oxide capacitance, width, and length. $V_\mathrm{GS}$ or the number of activated transistors typically encodes weights as gate voltages or parallel transistor counts.

However, $V_\mathrm{DS}$ also affects $I_\mathrm{D}$ in both regions, introducing deviations. $V_\mathrm{DS}$ is influenced by other transistors connected to the same node (Fig.~\ref{eDRAM-DRAMAIMC}) through local voltage modification. This effect is more pronounced in the linear region and partially mitigated by channel-length modulation ($\lambda \approx 0.1$–$0.3\,\mathrm{V^{-1}}$). Short-channel effects further increase nonlinearity at nanoscale, which cannot be fully compensated when multiple transistors drive a shared accumulation node ($C_\mathrm{acc}$).
\subsubsection{Subthreshold Operation Nonlinearity}
Nonlinearity also arises when $V_{\mathrm{GS}}$ drops below $V_{\mathrm{th}}$. Fig.~\ref{WriteNonlinearity} shows the p‑type transistor behavior during $C_\mathrm{acc}$ charge/discharge (see Fig.~\ref{eDRAM-DRAMAIMC}) across different $V_{\mathrm{GS}}$ levels. When $V_\mathrm{GS} < 0.37 V$, drain voltage departs from source voltage, indicating nonlinear operation. Shaded regions quantify deviation from linear response—larger height indicates stronger nonlinearity. Reliable analog computation requires $V_{\mathrm{GS}}$ across $C_\mathrm{acc}$ to exceed $V_{\mathrm{th}}$, as highlighted by the gray region.

\begin{figure}[t]
\vspace{-2mm}
\includegraphics[width=0.39\textwidth, trim=0 0 0 61, clip]{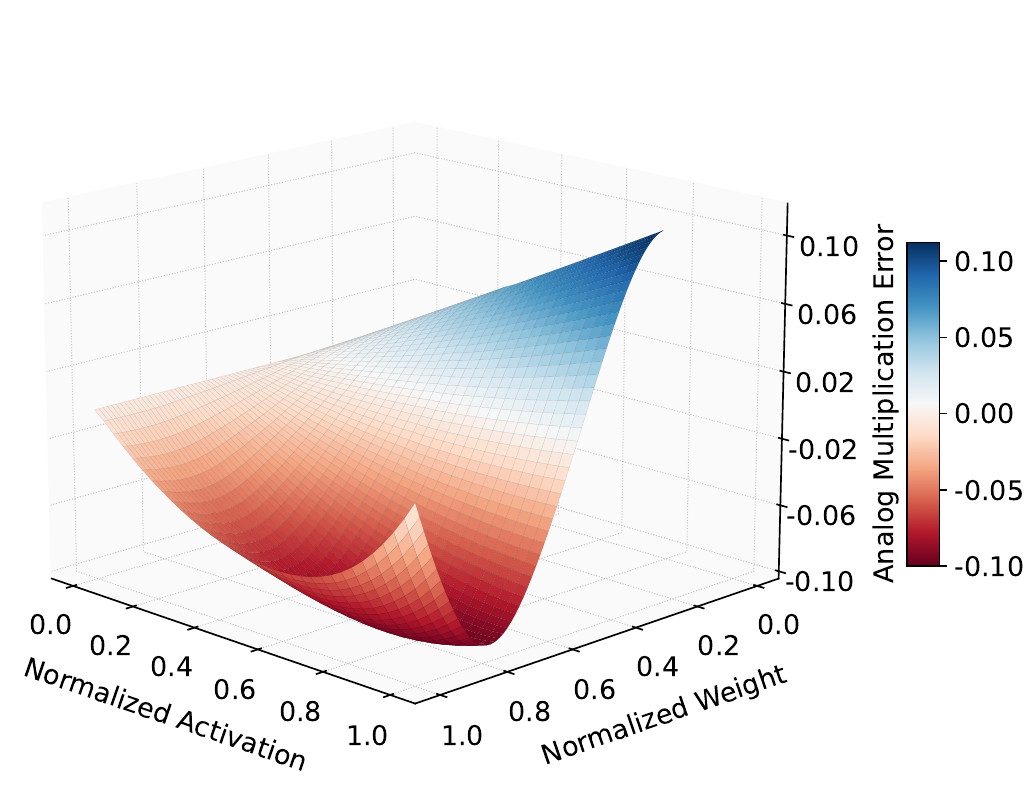}
\centering
\vspace{-4mm}
\caption{Difference between ideal linear multiplication and analog multiplication using eDRAM.}
\label{eDRAMNonlinearity}
\vspace{-4mm}
\centering
\end{figure}
\subsubsection{Voltage/Current Saturation}
Voltage and current saturation are significant nonlinearity sources in IMC accelerators~\cite{TCAD2022}. At large magnitudes, MAC output may saturate at supply rails (VDD/GND), and drive current may enter saturation, effectively truncating results and limiting dynamic range, thereby distorting output and degrading accuracy.

\subsubsection{Nonlinear Capacitor Charge/Discharge Behavior}
When a capacitor accumulates charge from multiplication transistors~\cite{ISLPED2019Baseline,DATE2025I,TCSII2022}, the charge/discharge rate depends on instantaneous voltage:
\begin{equation}
V_C(t) = V_{0}\left(1 - e^{-\tfrac{t}{RC}}\right),
\label{CapacitorCharge}
\end{equation}
where $R$ is the equivalent discharge resistance (potentially voltage- and device-dependent) and $C$ is the accumulation capacitance. The instantaneous rate is:
\begin{equation}
\frac{dV_C}{dt} = -\frac{V_{0}}{RC} \, e^{-\tfrac{t}{RC}}.
\label{CapacitorChargeRateDependenceToCharge}
\end{equation}
The discharge rate decreases over time and with decreasing voltage, producing nonlinear behavior.

This effect is less pronounced in current-mode logic (CML) accumulations using Kirchhoff's current law~\cite{ISLPED2019Baseline,DATE2025I,TCSII2022}. However, PWM-based schemes (more feasible and accurate at nanoscale than DAC-based methods~\cite{ISLPED2019Baseline,DAC2023,TCSI2020}) are affected by capacitor nonlinearity.

Fig.~\ref{eDRAMNonlinearity} compares ideal linear multiplication with eDRAM analog multiplication~\cite{ISSCC2021} via HSPICE simulations (Section~\ref{SEC:EXP}). Other DRAM/eDRAM accelerator nonlinearities~\cite{JSSC2024} are omitted for brevity. For small activations, multiplication error is negligible due to near-cutoff, approximately linear access transistor operation (Fig.~\ref{eDRAMNonlinearity}). For larger activations, transistor nonlinearity reduces linearity. Weights are mapped from $0.3$\,V (below $V_\mathrm{th}$) to $1$\,V ($V_{DD}$), normalized. For weights in $0.4$–$0.6$\,V, multiplication is nearly perfect with maximum errors of $-4.7$\% to $+5.1$\% across all activations (white area). For weights near zero, analog multiplication is overestimated by up to $+10.3$\%.
\begin{figure*}[t]
\vspace{-5mm}
\centering
\setlength{\tabcolsep}{2pt} 
\renewcommand{\arraystretch}{0.5} 
\begin{tabular}{ccc} 
\includegraphics[width=0.31\textwidth, trim=0 0 70 0, clip]{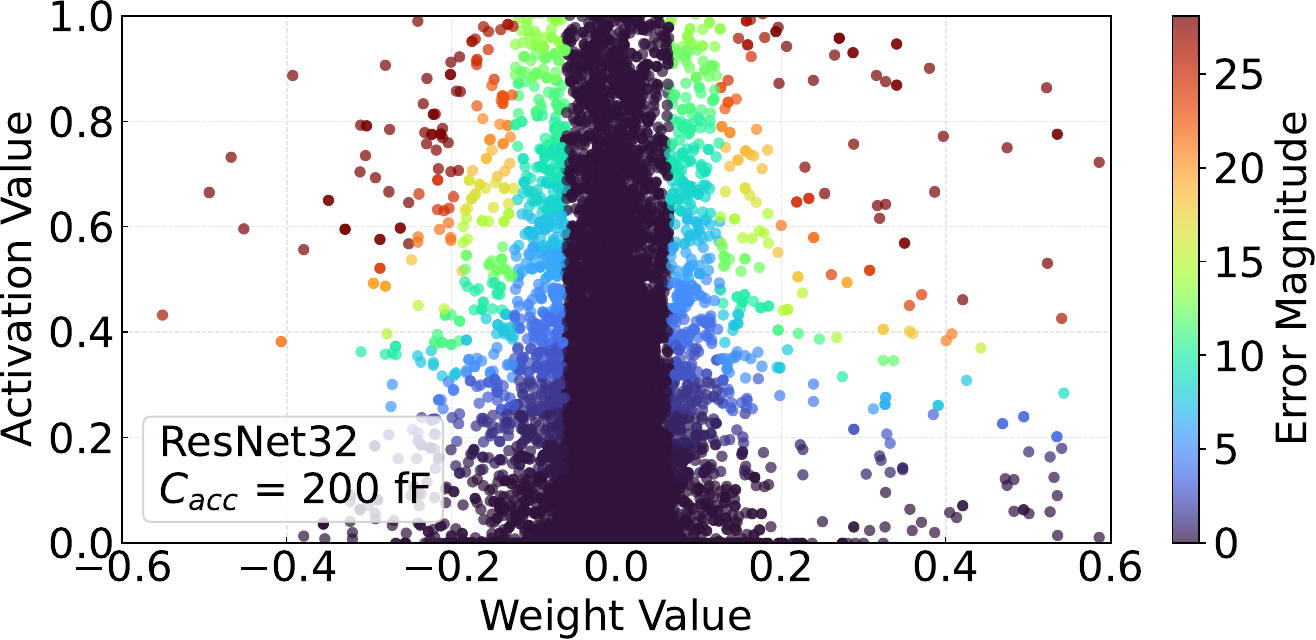} &
\includegraphics[width=0.30\textwidth, trim=20 0 70 0, clip]{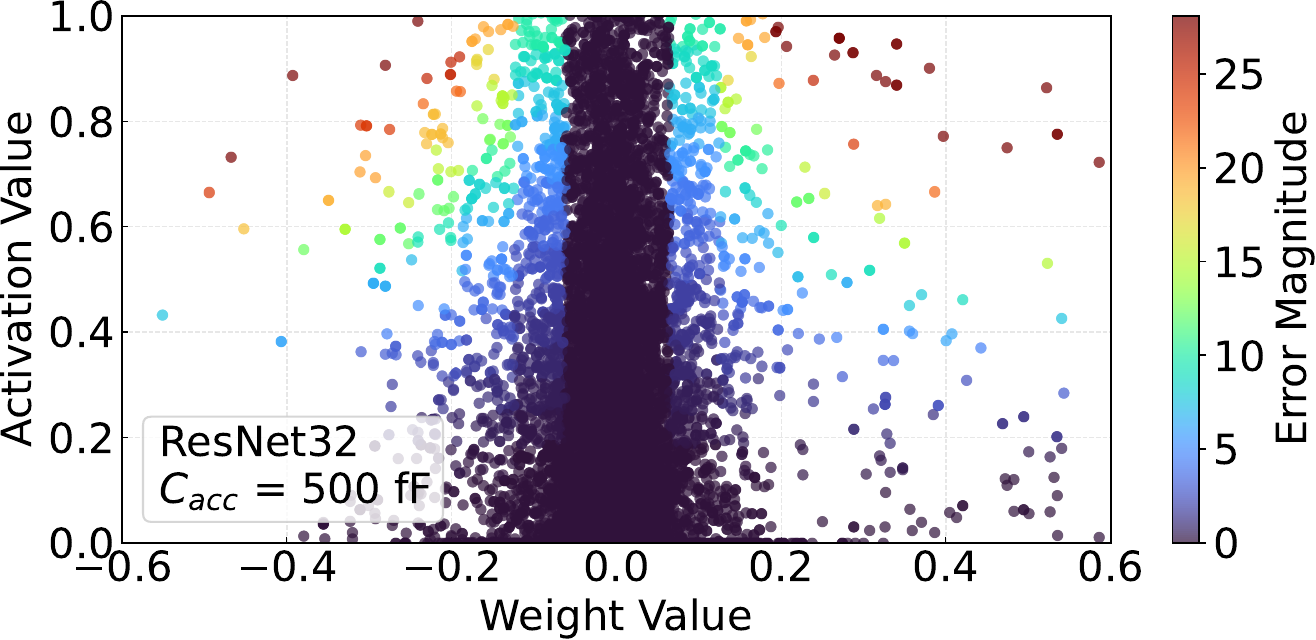} &
\includegraphics[width=0.34\textwidth, trim=20 0 0 0, clip]{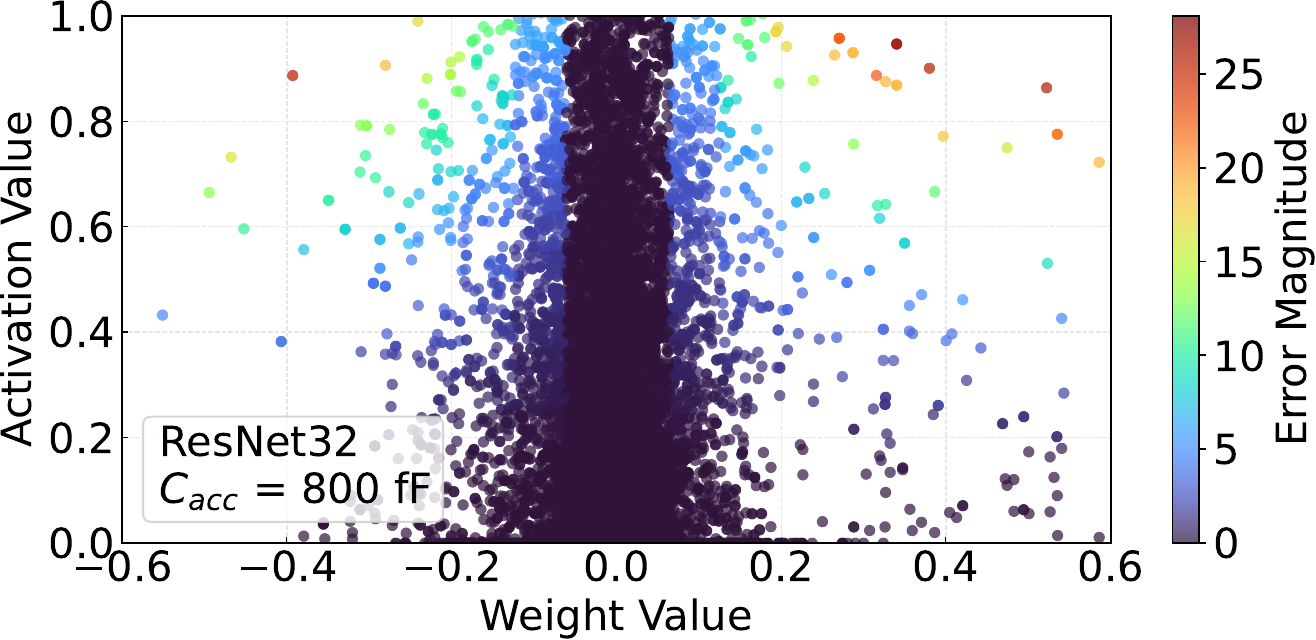} \\
\end{tabular}
\caption{Distribution of weight--activation pairs and analog MAC errors. Each point represents a weight--activation pair, with color indicating the absolute product error. Panels show ResNet32 for accumulation
capacitances ($C_\mathrm{acc}=200$--$800$\,fF). Errors increase with operand magnitude and depend on operand statistics and accumulation capacitance.}
\label{fig:ScatterError}
\vspace{-0.5cm}
\end{figure*}

\subsection{Motivation}
The impact of analog nonidealities is data-dependent and varies across layers and models. In particular, the distribution of weight--activation products, accumulation depth, and accumulation-capacitor behavior jointly determine the magnitude of computation error. Consequently, error characteristics are highly nonuniform and cannot be accurately captured by uniform or statistical assumptions alone, motivating a deeper analysis of data-dependent behavior in AIMC systems.

Fig.~\ref{fig:ScatterError} depicts the distribution of weight--activation products for the ResNet32 model under various accumulation-capacitor configurations. Owing to the extremely large number of products generated per model, we apply uniform random sampling within each layer using a sampling fraction of 0.001 and cap the number of selected products at 600 per layer. Thus, each point in Fig.~\ref{fig:ScatterError} represents up to 600 original product values. The resulting distributions exhibit an approximately zero-mean Gaussian behavior with a standard deviation of $\sigma \approx 0.6$. Weight--activation pairs with small magnitudes ($|w| \approx 0$) exhibit the lowest computation error, forming a narrow low-error band largely independent of activation value. This region corresponds to reduced sensitivity to nonideal device effects and limited variation in the transistor operating point. In contrast, larger-magnitude weights produce significantly higher errors, with error increasing with $|w|$ and, more prominently, higher activation levels. This trend is attributed to greater device nonlinearity, increased dependence on $V_{\!D\!S}$ variations, and enhanced disturbance of the shared analog accumulation node, collectively degrading MAC linearity and leading to early saturation and error amplification. Similar behavior is consistently observed across MobileNetV2, LeNet5, and ViT. This behavior reveals a fundamental trade-off in AIMC between operational voltage range and computational accuracy. While increasing the operational voltage range improves level separability and signal distinguishability, it also amplifies analog multiplication errors and increases the likelihood of premature saturation at the shared $C_{\mathrm{acc}}$, limiting the accuracy of analog in-memory MAC operations.

\section{Proposed Technique}
\label{SEC:PROP}
This work presents NOVA, a HARdware-aware Model Optimization for Nonlinear In-memory Computing, which is a hardware-aware fine-tuning framework that improves the inference accuracy of AIMC accelerators with zero power and performance overhead during inference. NOVA incorporates the nonlinear behavior of analog MAC operations into the training process by replacing the ideal linear MAC model with a hardware-aware nonlinear model of the target accelerator. By explicitly accounting for hardware-induced distortions, NOVA enables accurate deployment of neural networks on analog and mixed-signal accelerators. Without loss of generality, we use an eDRAM-based AIMC accelerator as the case study because, as discussed in Section~\ref{Sec:PRE}, it exhibits more pronounced nonlinear behavior than other AIMC implementations. Nevertheless, the proposed framework is generic and can be readily extended to other analog IMC architectures by incorporating their corresponding hardware nonlinear models.
\subsection{Hardware-Aware Adaptation for Accurate IMC}
The proposed technique models and compensates the aggregated effect of systematic AIMC nonidealities described in Section~\ref{NonidealitiesinAIMC}. In particular, the framework accounts for:

\textit{1- Transistor-level multiplication nonlinearity} – deviations in drain current ($I_\mathrm{d}$) as a nonlinear function of $V_{\mathrm{GS}}$ and $V_{\mathrm{DS}}$, which distort analog multiplication;  

\textit{2- Accumulation nonlinearity} – voltage-dependent behavior and saturation of the accumulation capacitor (C$_{acc}$) in DRAM/eDRAM-based MAC operations, which impacts accumulation accuracy; and  

\textit{3- Weight-mapping optimization} – distribution-aware adjustment of weight-to-voltage mapping and accumulation voltage swing to minimize saturation-induced accumulation error. 

\textbf{To the best of our knowledge, this is the first work that jointly models transistor input-voltage nonlinearity and accumulation-capacitor distortion in general MAC accelerators, and the first to incorporate distribution-aware weight mapping to mitigate accumulation error in DRAM/eDRAM-based analog MAC architectures.}

Building on this modeling framework, directly computing gradients for standard backpropagation while considering all interacting systematic nonlinearities (Section~\ref{NonidealitiesinAIMC}) is extremely costly in terms of processing power and, in some cases, computationally infeasible. To overcome this challenge, we propose a lightweight, hardware-aware fine-tuning technique. In this approach: 
\begin{itemize}
\item \textbf{Forward propagation} uses the nonlinear multiplication (based on $V_{\mathrm{GS}}$ and $V_{\mathrm{DS}}$) and the nonlinear accumulation function (capacitor discharge based on drain current).

\item \textbf{Backward propagation} utilizes a linear approximation to compute gradients, thereby controlling computational overhead efficiently. The main advantage of this approach is that any function close to linear can be used in the forward pass while keeping backward derivatives simple, ensuring gradient descent remains tractable.
\end{itemize}
This design enables the forward pass to closely reflect hardware behavior while maintaining simple, tractable derivatives during backpropagation, allowing gradient-based adaptation without full retraining.

Although NOVA’s backpropagation does not rely on the exact analytical gradients from the forward pass, the model still converges effectively and successfully minimizes the loss function. This is similar to several techniques in practice that approximate gradients while enabling effective optimization. In theory, backpropagation computes the exact gradient of the loss with respect to each parameter via the chain rule of differentiation. However, in practice, several widely used methods introduce approximations in the gradient computation process. For instance, mini-batch or stochastic gradient descent (SGD) computes the gradient on a subset of the data, forming a stochastic estimate of the true gradient \cite{JMLR:v18:17-214}. Additionally, binary neural networks, where the sign function has no true gradient, rely on a Straight-Through Estimator (STE) to approximate this issue \cite{NEURIPS2021_6e0cf80a}. More advanced methods, such as memory-efficient backpropagation, approximate activations, gradients, or update operations to reduce computational or memory costs, further approximating gradients relative to the exact analytical gradients from the forward pass \cite{NEURIPS2019_30c8e1ca}. Analogous to the Newton–Raphson method, which uses a linear approximation of a nonlinear function to iteratively refine its output, NOVA employs a linear function to estimate the derivative of the nonlinear forward propagation function.

This approximation is particularly critical in workloads, where MAC operations dominate computation. In conventional deep networks, MACs account for over $90\%$ of operations~\cite{verma2025mac}. In transformer architectures, matrix multiplications underlying self-attention and feed-forward layers constitute nearly the entire computational workload, with attention alone reported to reach up to $99.5\%$ of total computation in certain configurations~\cite{9927337}. In prior works, both multiplication and accumulation are typically assumed to be linear~\cite{isaac,puma2019}. While linear MACs are straightforward in the digital domain, these operations can deviate significantly from linearity in analog or semi-digital accelerators in different situations.

Our observations suggest that strict linearity is not a fundamental requirement for accurate neural computation. Instead of ideal linear multiply-and-accumulate operations, neural inference can rely on a broader class of pairwise aggregation functions, provided that the following conditions are satisfied:
\begin{enumerate}
    \item \textbf{Order-independence:} the aggregation result must be invariant to the ordering of the inputs.
    
    \item \textbf{Monotonicity:} modifying one input while keeping the remaining inputs constant should induce a consistent change in the output.
    
    \item \textbf{Differentiability:} the function should be differentiable, or admit a differentiable surrogate for gradient-based fine-tuning.
\end{enumerate}
Biological neural computation inherently operates in a nonlinear regime, yet it reliably processes complex information~\cite{neves2021bio}. This observation motivates our approach: analog in-memory accelerators can tolerate and even exploit device-level nonlinearities while maintaining accuracy. The key idea behind our approach is to incorporate the measured nonlinear behavior of analog multiplication and accumulation operations into the fine-tuning process.
These nonlinear behaviors are extracted from circuit-level simulations and modeled as hardware-aware pairwise aggregation functions for multiplication and accumulation during the fine-tuning process.
The resolution of the modeled nonlinear functions is determined by the effective quantization level of the accelerator. Consequently, the proposed framework inherently captures quantization effects while enabling the network to adapt to hardware-specific nonlinear behaviors observed in real analog accelerators.
By making the network aware of the nonlinear MAC operations, this approach improves accuracy and robustness without requiring perfect linearity in the underlying hardware. Given the dominance of MAC operations, this awareness substantially affects overall inference accuracy.

Algorithm~\ref{ProposedAlgorithm} explains the proposed hardware-adaptive fine-tuning procedure. The process begins with a standard floating-point training step (\textit{Step 1}), where the model is trained in FP mode for $N_{\text{fp}}$ epochs, to minimize the loss function and learn the $\theta_{\text{fp}}$ (initial set of parameters). 
This is followed by QAT in \textit{Step 2}, where the weights and activations are quantized, and the standard QAT method is applied. Calibration is an essential pre-step in QAT, where we determine the appropriate quantization parameters for the model, specifically the scaling factors and zero-points. During QAT, the weights and activations are quantized using these pre-calculated parameters. Both forward and backward passes are executed using ideal MAC operations with straight-through estimator (STE) for gradient computation, which helps to propagate gradients through quantized operations. The bit-widths $b_w$ (bit-width for weights) and $b_a$ (bit-width for activations) control precision of quantization for weights and activations, respectively. This step is carried out for $N_{\text{qat-std}}$ epochs.

In \textit{Step 3}, circuit-level nonlinearity characterization is performed to capture the intrinsic behavior of the underlying analog in-memory computing hardware. Specifically, detailed circuit simulations of the analog MAC units are carried out to model device- and circuit-induced deviations from ideal arithmetic operations. Based on these simulations, two hardware-dependent nonlinear operators are extracted: the multiplication function $\mathcal{F}_{\text{mul}}(\cdot)$, which models the non-ideal analog multiplication behavior, and the accumulation function $\mathcal{F}_{\text{acc}}(\cdot)$, which captures the distortions introduced during analog summation. These functions effectively models the hardware-specific response of the accelerator, accounting for nonlinearities, saturation effects, and other imperfections in the hardware.

Finally, \textit{Step 4} performs hardware-aware QAT using the nonlinear multiplication and aggregation functions extracted in Step 3. Unlike the earlier QAT phase, the forward pass replaces ideal MAC operations with hardware-aware nonlinear computations that capture the practical behavior of the target analog accelerator. Starting from $\theta_{\text{qat}}$, the model parameters are further refined to adapt the network to hardware-induced distortions and nonidealities.
During this phase, only the forward pass incorporates the hardware-aware nonlinear functions, while the backward pass continues to rely on ideal MAC operations and STE-based gradient propagation. This decoupled optimization strategy enables the model to learn hardware-adaptive representations while preserving stable and accurate gradient updates during fine-tuning. The resulting parameters, denoted by $\theta^\star$, represent the final hardware-adapted model weights. The number of hardware-aware QAT epochs is $N_{\text{qat-hw}}$.

This algorithm is designed to improve the performance of DNNs and transformer-based models when deployed on hardware accelerators with limited precision and nonideal characteristics. Ultimately, this approach helps the model to mitigate the effects of hardware-specific imperfections.

\begin{algorithm}[t]
\small
\caption{Hardware-Adaptive Fine-Tuning} for Analog Accelerator Precision
\KwIn{Dataset $\mathcal{D}$; NN $f_\theta$; bit-widths $(b_w, b_a)$; 
      epochs $(N_{\text{fp}}, N_{\text{qat-std}}, N_{\text{qat-hw}})$}
\KwOut{Hardware-adapted DNN weights $\theta^\star$}

\textbf{(STEP 1) Floating-point Training}\;
Train $f_\theta$ in standard FP mode for $N_{\text{fp}}$ epochs to obtain $\theta_{\text{fp}}$\;

\textbf{(STEP 2) Standard QAT}\;
Initialize quantization scales and zero-points from $(b_w, b_a)$\;
$\theta \leftarrow \theta_{\text{fp}}$\;
\For{$e \leftarrow 1$ \KwTo $N_{\text{qat-std}}$}{
   Quantize weights and activations\;
   Forward: use ideal quantized MAC operations\;
   Backward: apply STE-based gradient propagation\;
   Update $\theta$\;
}
$\theta_{\text{qat}} \leftarrow \theta$\;

\textbf{(STEP 3) Circuit-Level Nonlinearity Characterization}\;
Perform circuit-level simulations of analog multiplication and accumulation units\;
Extract nonlinear multiplication function $\mathcal{F}_{\text{mul}}(\cdot)$\;
Extract nonlinear accumulation function $\mathcal{F}_{\text{acc}}(\cdot)$\;

(STEP 4) Hardware-Aware Fine-Tuning\;
$\theta \leftarrow \theta_{\text{qat}}$\;
\For{$e \leftarrow 1$ \KwTo $N_{\text{qat-hw}}$}{
   Quantize weights and activations\;
   Forward: replace ideal MAC operations with 
$\mathcal{F}_{\text{mul}}(\cdot)$ and $\mathcal{F}_{\text{acc}}(\cdot)$\;
   Backward: use ideal MAC for gradients (STE)\;
   Update $\theta$\;
}
$\theta^\star \leftarrow \theta$\;
\label{ProposedAlgorithm}
\end{algorithm}
\subsection{Differentiable Nonlinear MAC Abstraction}

To enable hardware-aware fine-tuning of AIMC systems, we seek an analytical abstraction relating activation–weight interactions to bitline voltage dynamics under realistic device behavior. Unlike ideal digital MAC, analog in-memory computing exhibits strong nonidealities from voltage-dependent currents, finite bitline capacitance, and transistor operating-region transitions, collectively inducing nonlinear accumulation beyond linear models.

\textbf{Ideal linear accumulation.} Under idealized activation- and weight-independent discharge current, the bitline dynamics reduce to a first-order linear capacitor discharge model:
\begin{equation}
V_{\mathrm{BL}}(a,w) = V_{\mathrm{pre}} - a w\frac{I_{\mathrm{unit}} T_{\mathrm{unit}}}{C_{\mathrm{BL}}}.
\end{equation}
Here, $V_{\mathrm{BL}}$ is the instantaneous bitline voltage, $V_{\mathrm{pre}}$ the precharged voltage, $a$ the input activation, $w$ the stored weight, $I_{\mathrm{unit}}$ and $T_{\mathrm{unit}}$ the nominal unit current and evaluation window, and $C_{\mathrm{BL}}$ the total bitline capacitance. Under these assumptions, the bitline behaves as an ideal linear integrator with charge proportional to $aw$, and linear superposition holds exactly.

However, this ideal regime is not physically realizable. In practice, discharge current is a nonlinear function of device and circuit state, typically $I(V_{\mathrm{BL}}, V_{\mathrm{GS}}, V_{\mathrm{DS}})$. As $V_{\mathrm{BL}}$ evolves, transistors transition between operating regions (subthreshold, linear, saturation), and $C_{\mathrm{BL}}$ may vary due to parasitic effects. These nonlinearities violate the constant-current assumption, breaking strict linear proportionality and requiring nonlinear dynamical modeling.

\textbf{Saturation-region behavior.} When access transistors operate in saturation ($V_{\mathrm{DS}} \ge V_{\mathrm{GS}} - V_{\mathrm{th}}$), the aggregate discharge current is:
\begin{equation}
I_{\mathrm{total}}(V_{\mathrm{BL}}) = w \cdot I_{\mathrm{D}}\big|_{V_{\mathrm{DS}} = V_{\mathrm{BL}}}.
\label{eq:I_total_sat}
\end{equation}
With negligible channel-length modulation ($\lambda \to 0$), the current becomes independent of $V_{\mathrm{BL}}$, preserving ideal linear accumulation with $I_{\mathrm{unit}} = \frac{1}{2} \mu C_{\mathrm{ox}} \frac{W}{L} (V_{\mathrm{GS}}-V_{\mathrm{th}})^2$. For scaled technologies, non-zero $\lambda$ introduces weak $V_{\mathrm{BL}}$ dependence, but deviations remain bounded during initial discharge, allowing linear approximations before triode-region entry.

\textbf{Nonlinear triode-region dynamics.} As the bitline discharges further, the transistor enters the triode region, where drain current becomes a strong nonlinear function of $V_{\mathrm{BL}}$. The bitline dynamics are governed by:
\[
C_{\mathrm{BL}}\frac{dV_{\mathrm{BL}}}{dt} = - I_{\mathrm{triode}}(V_{\mathrm{BL}}),
\]
where $I_{\mathrm{triode}}(\cdot)$ is the triode-region drain current. Unlike the ideal case, the right-hand side depends explicitly on $V_{\mathrm{BL}}$, yielding a nonlinear first-order differential equation where the discharge rate varies with the instantaneous operating point, breaking the linear MAC assumption.

Integrating over the evaluation window from precharge to final voltage gives:
\begin{equation}
\int_{V_{\mathrm{pre}}}^{V_{\mathrm{BL}}(a,w)} \frac{dV}{(V_{\mathrm{GS}}-V_{\mathrm{th}})V - \frac{V^2}{2}} = - aw T_{\mathrm{unit}} \frac{\beta}{C_{\mathrm{BL}}}.
\label{eq:triode_integral}
\end{equation}
The left-hand side reflects voltage-dependent discharge slowing as $V_{\mathrm{BL}}$ drops; the right-hand side captures continuous-time accumulation of cell contributions via $aw$, $T_{\mathrm{unit}}$, and $\beta/C_{\mathrm{BL}}$. Evaluating the integral yields:
\begin{equation}
\ln
\left(
\frac{
V_{\mathrm{BL}}(a,w)\left(2(V_{\mathrm{GS}}-V_{\mathrm{th}})-V_{\mathrm{pre}}\right)
}
{
V_{\mathrm{pre}}\left(2(V_{\mathrm{GS}}-V_{\mathrm{th}})-V_{\mathrm{BL}}(a,w)\right)
}
\right)
=
- awkT_{\mathrm{unit}},
\label{eq:triode_nonlinear}
\end{equation}
where $k = \frac{\beta(V_{\mathrm{GS}}-V_{\mathrm{th}})}{C_{\mathrm{BL}}}$ is the effective triode discharge coefficient. The logarithm arises from integrating a rational function, reflecting multiplicative rather than additive discharge dynamics. Unlike linear MAC, the logarithmic structure indicates compressed, input-dependent response due to transistor nonlinearity, where increasing current is progressively counteracted by decreasing overdrive.

Overall, the computation is no longer simple linear accumulation but a physics-driven nonlinear transformation. Equation~\ref{eq:triode_nonlinear} shows that as $aw$ increases, discharge slows, producing compressed response. Nevertheless, the mapping remains continuous, monotonic, and differentiable within normal operation, enabling gradient-based hardware-aware fine-tuning.

Motivated by this, we abstract analog computation as:
\[
y = \mathcal{A}\big(\mathcal{F}(a_i,w_i;\theta_{\mathrm{device}})\big),
\]
where $\mathcal{F}(\cdot)$ models device-level nonlinear multiplication and $\mathcal{A}(\cdot)$ captures shared bitline accumulation. $\theta_{\mathrm{device}}$ encodes hardware-specific characteristics. Conventional MAC arises when $\mathcal{F}(a,w)=aw$ and $\mathcal{A}(\cdot)=\sum(\cdot)$; our formulation generalizes this by allowing realistic nonlinear dynamics while remaining differentiable under normal conditions.

During fine-tuning, the loss $\mathcal{L} = \mathcal{L}(V_{\mathrm{BL}})$ requires gradients:
\[
\frac{\partial \mathcal{L}}{\partial w}
=
\frac{\partial \mathcal{L}}{\partial V_{\mathrm{BL}}}
\cdot
\frac{\partial V_{\mathrm{BL}}}{\partial w}.
\]
The first term propagates from subsequent layers; the second captures local hardware response. Under ideal linear MAC, $\partial V_{\mathrm{BL}}/\partial w = - a I_{\mathrm{unit}}T_{\mathrm{unit}}/C_{\mathrm{BL}}$ is constant. Under our nonlinear abstraction, the derivative is input- and state-dependent. Differentiating Eq.~\ref{eq:triode_nonlinear} implicitly:
\begin{equation}
\frac{\partial V_{\mathrm{BL}}}{\partial w}
=
-
\frac{
a k T_{\mathrm{unit}}
}{
\displaystyle
\frac{\partial}{\partial V_{\mathrm{BL}}}
\ln
\left(
\frac{
V_{\mathrm{BL}}
\left(2(V_{\mathrm{GS}}-V_{\mathrm{th}})-V_{\mathrm{pre}}\right)
}
{
V_{\mathrm{pre}}
\left(2(V_{\mathrm{GS}}-V_{\mathrm{th}})-V_{\mathrm{BL}}\right)
}
\right)
}.
\end{equation}
The gradient magnitude thus adapts to the circuit operating point: compressed regions yield smaller effective gradients, while high-sensitivity regions propagate larger updates. This differentiable abstraction enables neural optimization to incorporate realistic analog behavior during forward propagation while supporting stable gradient computation during backpropagation, preserving compatibility with standard training pipelines without requiring non-differentiable surrogates.

\section{Experimental Evaluations}
\label{SEC:EXP}
In this section, we evaluate the proposed technique, NOVA, on various eDRAM-based accelerator configurations and compare its accuracy improvements against previously proposed accuracy-enhancement methods. It is worth noting that no prior technique has been developed for DRAM/eDRAM structures; therefore, we apply accuracy-improvement methods originally proposed for NVMs~\cite{TCAD2022, Nature2023} to DRAM/eDRAM technologies.

\subsection{Methodology}
To evaluate NOVA, we implement it on representative architectures, including ResNet32, ViT-tiny, MobileNetV2, and LeNet5, using PyTorch, and train them on two NVIDIA H100 GPUs utilizing the CIFAR-10, ImageNet, and MNIST datasets.

The initial training phases involved full precision training followed by QAT. Our experiments focused on improving both accuracy and performance metrics under systematic and nonsystematic nonidealities.

Circuit-level behavior, which constitutes a major source of systematic non-idealities in analog IMC accelerators, was modeled using an analytical hardware-aware formulation derived from device-level analog accumulation dynamics. Unlike exhaustive HSPICE-based simulation of all activation–weight combinations, this formulation captures key transistor- and circuit-level effects, such as leakage and capacitor discharge nonlinearity, in a compact and computationally efficient manner. During both fine-tuning and inference, the nonlinear accumulation response is evaluated directly through a custom CUDA kernel with minimal overhead. This kernel is integrated into PyTorch via a Python wrapper and a custom autograd function, enabling efficient hardware-aware matrix multiplication while accurately emulating the realistic circuit behavior of accelerators such as eDRAM-CIM \cite{eDRAMCIM2021}, MAC-DO \cite{MAC-DO}, analog eDRAM \cite{ISSCC2021}, and semi-digital eDRAM \cite{ISLPED2019Baseline}.

The forward pass incorporates realistic hardware-aware analog computation without disrupting gradient propagation, while the backward pass preserves stable gradient estimation for efficient fine-tuning. This enables accurate emulation of low-precision IMC behavior and allows the model to adapt effectively to underlying hardware nonidealities.

Finally, NOVA's results were compared against several benchmarks, including NEAT \cite{TCAD2022}, HAT \cite{Nature2023}, and the baseline model. NOVA consistently achieved the highest accuracy among all evaluated methods.

\subsection{Experimental Results}

\subsubsection{Circuit-Level Simulations}
At the circuit level, we implemented four analog and semi-analog computing techniques in DRAM/eDRAM structures: eDRAM-CIM~\cite{eDRAMCIM2021}, MAC-DO~\cite{MAC-DO}, analog eDRAM~\cite{ISSCC2021}, and semi-digital eDRAM~\cite{ISLPED2019Baseline}. To extract the nonlinear behavior of each accelerator, all designs were implemented using the 16\,nm LP/HP multi-gate predictive technology models for DRAM/eDRAM devices.

\begin{figure}[t]
\vspace{-2mm}
\includegraphics[width=0.45\textwidth]{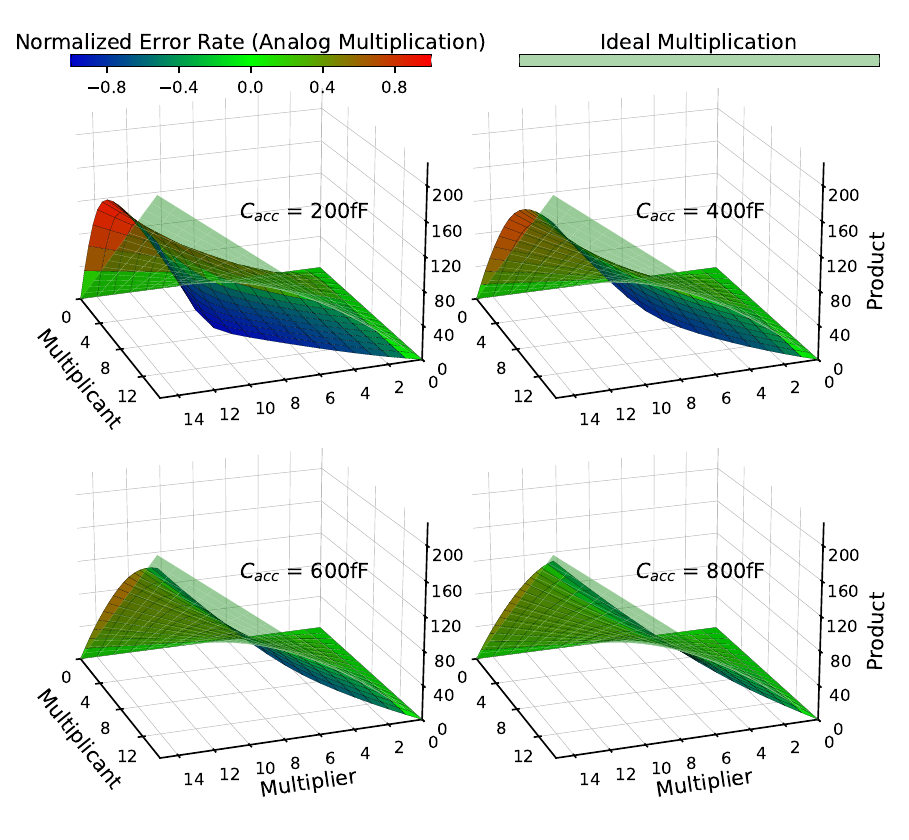}
\centering
\vspace{-6mm}
\caption{Effect of accumulation capacitor size on the nonlinearity of analog multiplication.}
\label{EffectOfCaccOnNonlinearity}
\centering
\end{figure}

The influence of the accumulation capacitor size on multiplication linearity is illustrated in Fig.~\ref{EffectOfCaccOnNonlinearity} for the technique presented in~\cite{ISLPED2019Baseline}. As results show; larger capacitors yield multiplication results closer to the ideal linear case. In our setup, the standard deviation of multiplication nonlinearity (for $0\times0$ to $15\times15$) for $C_\mathrm{acc}$ values of 200\,fF, 400\,fF, 600\,fF, and 800\,fF are 42.2, 27.8, 17.1, and 11.5, respectively. Although increasing $C_\mathrm{acc}$ improves linearity, it introduces two challenges: (i) reduced voltage swing, which complicates resolving small levels with ADCs and increases quantization error, and (ii) greater susceptibility to environmental noise and process variations, potentially increasing output errors.

\subsubsection{Accuracy}
\label{Accuracy}
Two primary factors affecting the accuracy of models running on in-memory accelerators are nonlinearity and noise. We evaluate ResNet32 and ViT- tiny on CIFAR-10, MobileNetV2 on ImageNet, and LeNet5 on MNIST. Different $C_\mathrm{acc}$ values introduce varying levels of nonlinearity in the MAC operations; therefore, we sweep $C_\mathrm{acc}$ from 100\,fF to 1000\,fF. Smaller $C_\mathrm{acc}$ values lead to larger voltage swings at the accelerator output, which in turn increases nonlinearity.

To assess the impact of noise, we consider Gaussian noise distributions with standard deviations up to 0.018 for ResNet32 and MobileNetV2, and up to 2.75 for LeNet5. The higher noise range for LeNet5 is chosen to evaluate its robustness under more extreme conditions.

\begin{figure}[t]
\vspace{-4mm}
\includegraphics[width=0.48\textwidth]{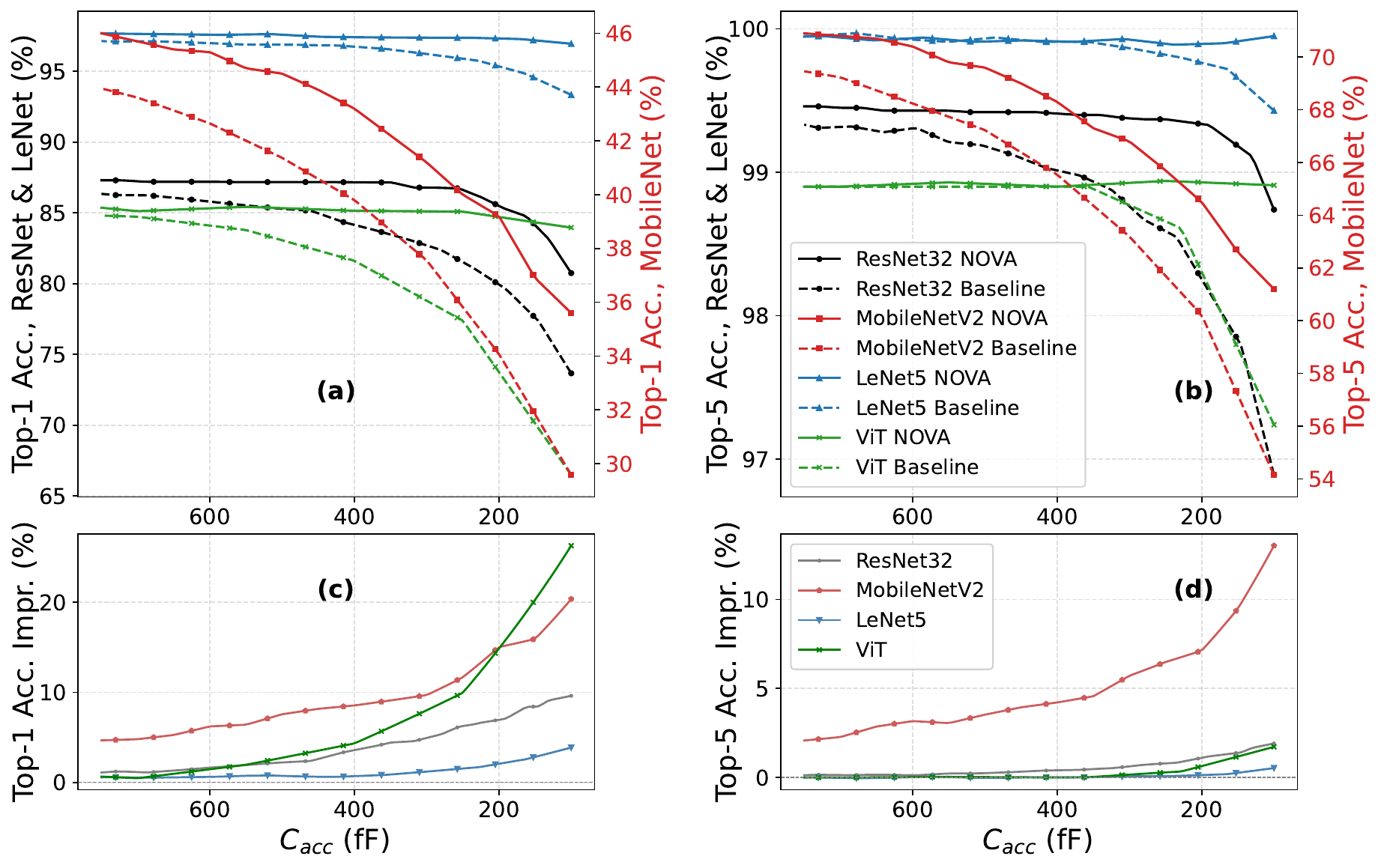}
\centering
\vspace{-2mm}
\caption{
Top-1 (a) and Top-5 (b) accuracy under noise-free conditions for different $C_\mathrm{acc}$ values, along with the corresponding accuracy improvements in (c) and (d). ‘Impr.’ denotes improvement and ‘Acc.’ denotes accuracy.}
\label{AccuracyWithoutNoise}
\vspace{-5mm}
\centering
\end{figure}

\textbf{Accuracy in Ideal Environment}  
Top-1 and Top-5 accuracies for the baseline and NOVA in a noise-free environment are presented in Fig.~\ref{AccuracyWithoutNoise} (a) and (b), respectively. As the results show, the accuracy of all models trained using the proposed technique is considerably improved compared to the baseline, especially at lower $C_\mathrm{acc}$ values, where the accelerator nonlinearity is higher.

In the noise-free evaluation, ResNet32 (trained on CIFAR-10) and MobileNetV2 (trained on ImageNet) are highly sensitive to decreases in $C_\mathrm{acc}$. For instance, with $C_\mathrm{acc} = 1000$\,fF, ResNet32 achieves Top-1 and Top-5 accuracies of 86.73\% and 99.40\%, respectively, while MobileNetV2 achieves 45.82\% and 70.66\%. LeNet5 achieves higher accuracy, reaching 97.43\% and 99.92\% for Top-1 and Top-5, respectively. At this $C_\mathrm{acc}$, the maximum voltage swing during MAC operations is 104\,mV, and the highest MAC output error remains below 5.5\%. However, using larger $C_\mathrm{acc}$ introduces two main challenges: (i) higher area overhead for fabricating larger capacitors, which increases leakage and dynamic power per MAC operation, and (ii) greater sensitivity to noise, requiring more precise ADCs which are challenging in nanoscale fabrication.

Reducing $C_\mathrm{acc}$ to 100\,fF decreases the Top-1 accuracy of ResNet32, MobileNetV2, and LeNet5 to 73.67\%, 29.58\%, and 93.34\%, and Top-5 accuracy to 96.89\%, 54.15\%, and 99.43\%, respectively. This corresponds to relative Top-1 reductions of 15.06\%, 35.44\%, and 4.20\%. At 100\,fF, the accelerator nonlinearity reaches 21\% for the largest MAC outputs of 812\,mV, explaining the substantial accuracy drop in linearly trained models.

By incorporating the accelerator’s nonlinear behavior during fine-tuning through a derived analytical formulation, the accuracy improves. For comparison, with $C_\mathrm{acc} = 1000$\,fF in a noise-free environment, ResNet32, MobileNetV2, LeNet5, and ViT-tiny achieve Top-1 accuracies of 87.35\%, 47.4\%, 97.72\%, and 85.37\% and Top-5 accuracies of 99.54\%, 72.4\%, 72\%, and 98.91\% respectively. The average improvement in this case is 0.62\% for Top-1 and 0.38\% for Top-5 accuracy.

These improvements are even more pronounced at smaller $C_\mathrm{acc}$ values. For $C_\mathrm{acc} = 100$\,fF, Top-1 accuracies in a noise-free environment reach 80.75\%, 35.6\%, 96.95\%, and 83.96\% for ResNet32, MobileNetV2, LeNet5, and ViT-tiny respectively, while Top-5 accuracies reach 98.74\%, 61.2\%, 99.95\%, and 98.91. This corresponds to Top-1 improvements of 7.08\%, 6.02\%, 3.61\%, and 17.47\% over the baseline for ResNet32, MobileNetV2, LeNet5, and ViT-tiny, respectively. Figs.~\ref{AccuracyWithoutNoise} (c) and (d) illustrate these improvements, which increase as $C_\mathrm{acc}$ decreases. This behavior arises because the NOVA enhances the model’s robustness to accelerator nonlinearity. For example, with $C_\mathrm{acc} = 100$\,fF, the Top-1 accuracy improvement reaches approximately 26.27\% and the Top-5 improvement 13.01\%.

\textbf{Accuracy in the Presence of Noise}  
Analog computing is highly sensitive to noise, so we evaluated the combined impact of noise and accelerator nonlinearity. We injected zero-mean Gaussian noise with varying standard deviations to emulate environmental fluctuations. This perturbs the accelerator output voltage, causing deviations in MAC results. As expected, increasing noise reduces model accuracy. However, accelerators with higher output voltage swing are more robust because the relative noise magnitude decreases. A higher swing is achieved by reducing $C_\mathrm{acc}$, although this also increases nonlinearity.

\begin{figure}[!t]
\vspace{0mm}
    \centering
    \vspace{-3mm}

    \subfloat[ResNet32 on CIFAR-10]{%
        \begin{minipage}{0.85\linewidth}
            \centering
            \includegraphics[
                width=\linewidth,
                trim=0 0 0 20,
                clip
            ]{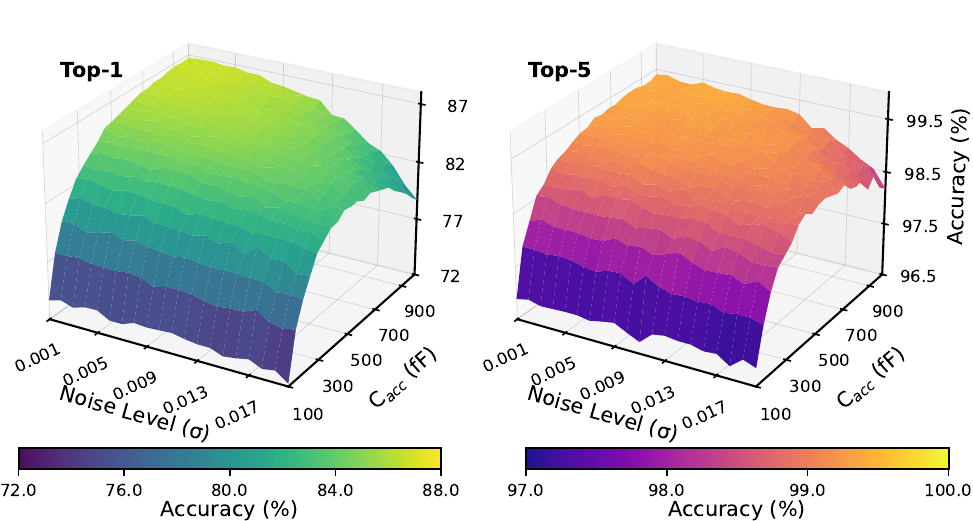}%
            \label{fig:ResnetTop1_Top5_Baseline}
        \end{minipage}
    }

    \vspace{-3mm}

    \subfloat[MobileNetV2 on ImageNet]{%
        \begin{minipage}{0.85\linewidth}
            \centering
            \includegraphics[
                width=\linewidth,
                trim=0 0 0 20,
                clip
            ]{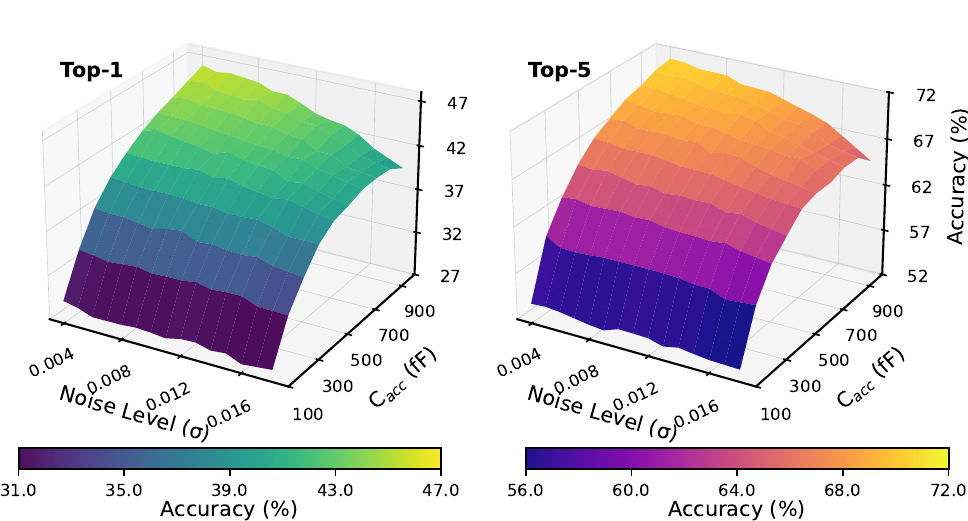}%
            \label{fig:MobileNetTop1_Top5_Baseline}
        \end{minipage}
    }

    \vspace{-3mm}

    \subfloat[LeNet5 on MNIST]{%
        \begin{minipage}{0.85\linewidth}
            \centering
            \includegraphics[
                width=\linewidth,
                trim=0 0 0 20,
                clip
            ]{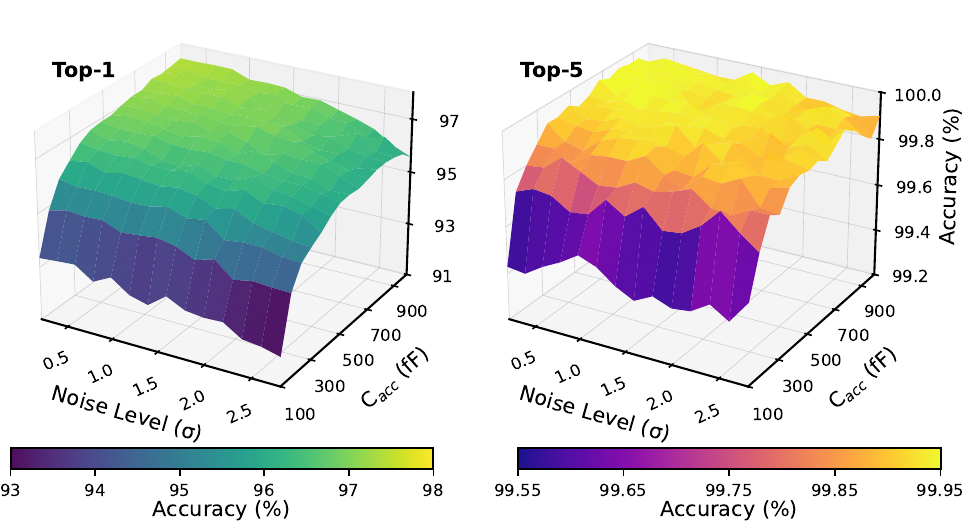}%
            \label{fig:LeNetTop1_Top5_Baseline}
        \end{minipage}
    }

    \vspace{-3mm}

    \subfloat[ViT-tiny on CIFAR-10]{%
        \begin{minipage}{0.85\linewidth}
            \centering
            \includegraphics[
                width=\linewidth,
                trim=0 0 0 20,
                clip
            ]{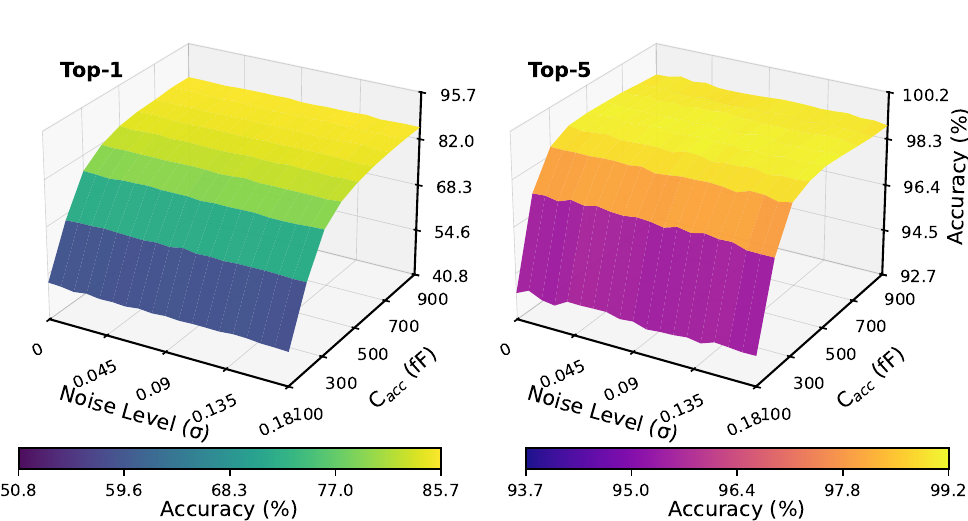}%
            \label{fig:ViTTop1_Top5_Baseline}
        \end{minipage}
    }

    \caption{Accuracies of baseline-trained models for
    (a) ResNet32 on CIFAR-10,
    (b) MobileNetV2 on ImageNet,
    (c) LeNet5 on MNIST, and
    (d) ViT-tiny on CIFAR-10 under varying noise levels and
    $C_{\mathrm{acc}}$ values.}
    \label{fig:Top1_Top5_Baseline}

    \vspace{-6mm}
\end{figure}

As shown in Fig.~\ref{fig:Top1_Top5_Baseline}, when the noise standard deviation increases from 0 to 0.018 with $C_\mathrm{acc}=100$\,fF, Top-1 accuracy drops by 4.15\% for ResNet32 and 1.95\% for MobileNetV2; for LeNet5, increasing the standard deviation from 0 to 2.75 reduces accuracy by 1.34\%. For the same noise levels but $C_\mathrm{acc}=1000$\,fF, the drops become 14.77\%, 9.30\%, and 1.91\%, respectively. This shows that reducing the MAC output amplitude amplifies the impact of noise on accuracy (visible as the slope in Fig.~\ref{fig:Top1_Top5_Baseline}). At the highest noise level, baseline Top-1 accuracies for ResNet32, MobileNetV2, and LeNet5 are 82.86\%, 40.32\%, and 96.13\%, achieved with $C_\mathrm{acc}$ values of 470\,fF, 630\,fF, and 720\,fF, respectively. Corresponding Top-5 accuracies are 98.89\%, 65.83\%, and 99.96\%.

\begin{figure}[!t]
\vspace{0mm}
    \centering
    \vspace{-3mm}

    \subfloat[ResNet32 on CIFAR-10]{%
        \includegraphics[width=0.85\linewidth, trim=0 0 0 20, clip]
        {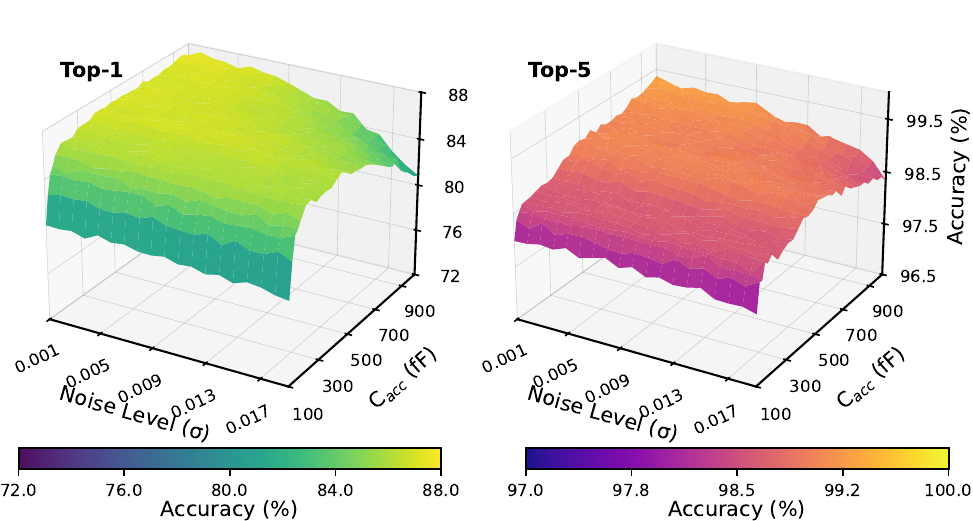}%
        \label{fig:ResnetTop1_Top5_Proposed}
    }
    \vspace{-3mm}
    \subfloat[MobileNetV2 on ImageNet]{%
        \includegraphics[width=0.85\linewidth, trim=0 0 0 20, clip]
        {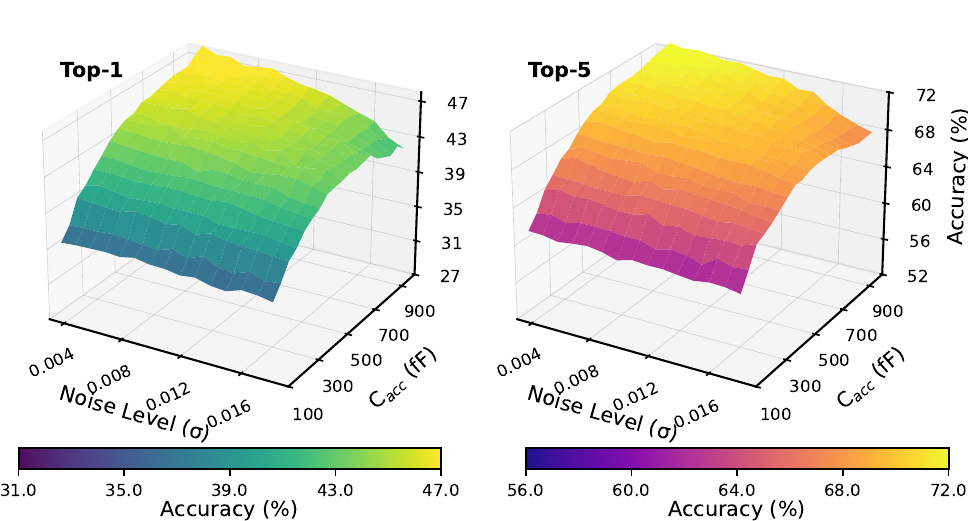}%
        \label{fig:MobileNetTop1_Top5_Proposed}
    }
    \vspace{-3mm}
    \subfloat[LeNet5 on MNIST]{%
        \includegraphics[width=0.85\linewidth, trim=0 0 0 20, clip]
        {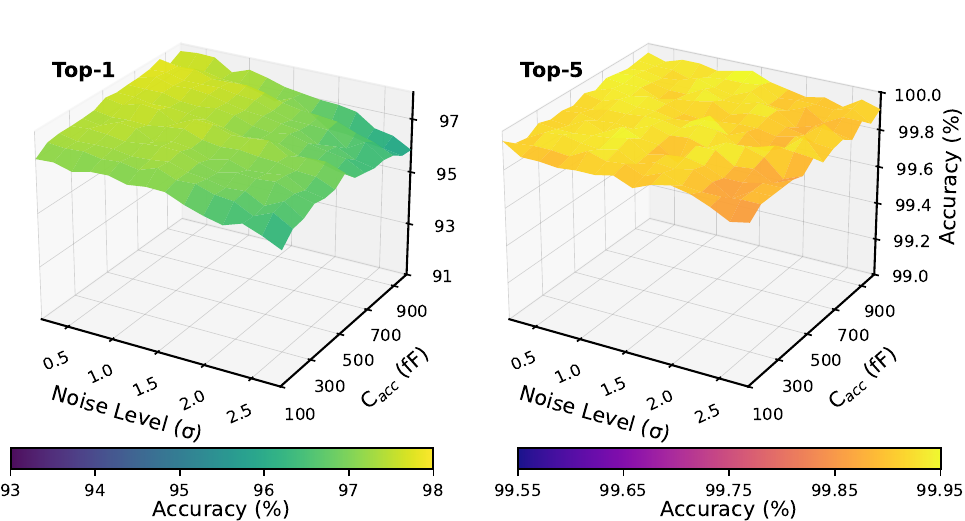}%
        \label{fig:LeNetTop1_Top5_Proposed}
    }
    \vspace{-3mm}
    \subfloat[ViT-tiny on CIFAR-10]{%
        \includegraphics[width=0.85\linewidth, trim=0 0 0 20, clip]
        {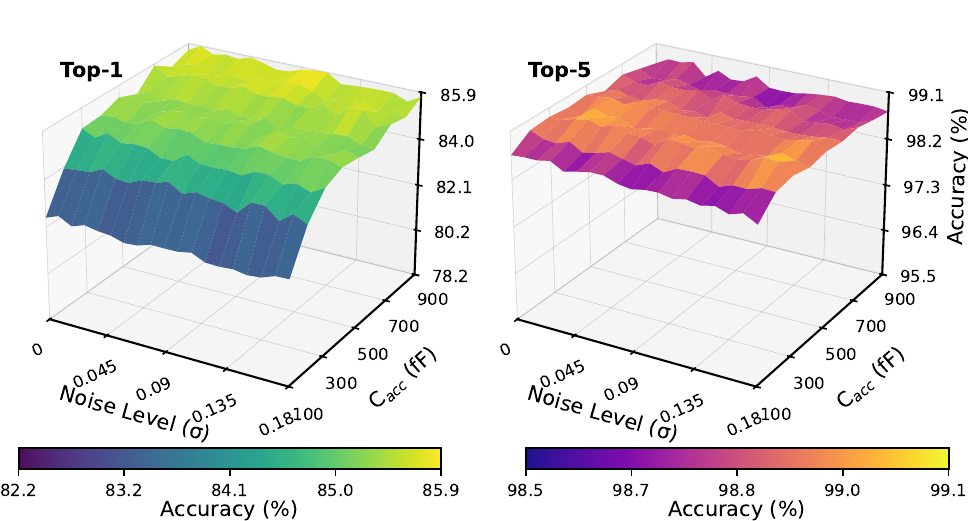}%
        \label{fig:ViTTop1_Top5_Proposed}
    }

    \caption{Accuracies of models fine-tuned with NOVA for (a) ResNet32 on CIFAR-10,
    (b) MobileNetV2 on ImageNet, (c) LeNet5 on MNIST, and
    (d) ViT-tiny on CIFAR-10 under varying noise levels and
    $C_{\mathrm{acc}}$.}
    \label{fig:Top1_Top5_Proposed}

    \vspace{-5mm}
\end{figure}

Fig.~\ref{fig:Top1_Top5_Proposed} shows that incorporating nonlinearity-aware training (NOVA) improves robustness and accuracy under various noise conditions. At the highest noise level, Top-1 accuracy increases by 6.90\%, 7.20\%, 3.83\%, and 31.69\% for ResNet32, MobileNetV2, LeNet5, and ViT-tiny, respectively, recovering a portion of the noise-induced degradation. These improvements are achieved with smaller $C_\mathrm{acc}$ values of 210\,fF, 560\,fF, 450\,fF, and 100\,fF, respectively, demonstrating that nonlinearity-aware training enables higher accuracy while reducing area and energy overheads. Top-5 accuracies similarly increase to 97.82\%, 60.96\%, 99.84\%, and 98.5\%.

\subsubsection{Comparison with Previous Proposals}
To the best of our knowledge, no prior work has explicitly addressed the nonlinearities of in-memory MAC operations in DRAM and eDRAM accelerators. The closest related studies focus on nonidealities in NVMs. Among these, NEAT~\cite{TCAD2022} is a technique designed to improve the accuracy and energy efficiency of neural networks implemented on 1T-1R memristive crossbars. NEAT analyzes transistor-induced nonlinearities and constrains neural network weights to operate within the transistor’s linear regime through iterative retraining. Another relevant approach, Hardware-Aware Training (HAT)~\cite{Nature2023}, introduces a memristive crossbar-based analog computing system capable of performing MAC operations directly within memory arrays using 1T-1R cells. HAT mitigates nonlinear transistor behavior and improves computational accuracy while maintaining energy efficiency.
\begin{table}[b]
\vspace{-5mm}
\centering
\caption{Comparison of Top-1 and Top-5 accuracies with previously proposed techniques for IMC nonlinearities.}
\label{accuracy_comparison}
\vspace{-2mm}
\resizebox{\columnwidth}{!}{
\begin{tabular}{lcccccccc}
\toprule
 & \multicolumn{2}{c}{\textbf{Baseline (\%)}}
 & \multicolumn{2}{c}{\textbf{NEAT\cite{TCAD2022} (\%)}}
 & \multicolumn{2}{c}{\textbf{HAT\cite{Nature2023} (\%)}}
 & \multicolumn{2}{c}{\textbf{NOVA (\%)}} \\
\cmidrule(r){2-3}\cmidrule(lr){4-5}\cmidrule(lr){6-7}\cmidrule(l){8-9}
\textbf{Model} & Top-1 & Top-5 & Top-1 & Top-5 & Top-1 & Top-5 & Top-1 & Top-5 \\
\midrule
ResNet32     & 77.04 & 97.55 & 71.94 & 97.84 & 77.06 & 97.70 & \textbf{86.50} & \textbf{99.36} \\
MobileNetV2  & 42.44 & 67.90 & 37.34 & 63.41 & 41.94 & 67.87 & \textbf{44.72} & \textbf{69.70} \\ 
LeNet5      & 88.98 & 98.30 & 94.32 & 99.62 & 93.97 & 98.55 & \textbf{94.96} & \textbf{99.69}\\ 
ViT-tiny      & 81.62 & 98.9 & 39.96 & 91.48 & 81.47 & 98.92 & \textbf{85.30} & \textbf{98.97} \\
\bottomrule
\end{tabular}
}
\end{table}
In this work, we adapt both NEAT and HAT to account for the nonlinearities of an eDRAM-based accelerator~\cite{ISLPED2019Baseline}. Table~\ref{accuracy_comparison} summarizes the Top-1 and Top-5 accuracies of ResNet32, MobileNetV2, LeNet5, and ViT-tiny across the baseline, NEAT, HAT, and our proposed technique. NEAT achieves Top-1 accuracies of 71.94\%, 37.34\%, 94.32\%, and 39.96\% while HAT improves them to 77.06\%, 41.94\%, 93.97\%, and 81.47\%. This table presents some of the most important results of the paper: our method further improves Top-1 accuracy to 86.50\%, 44.72\%, 94.96\%, and 85.30\%, corresponding to average gains of 16.98\% over NEAT and 4.26\% over HAT.

For Top-5 accuracy, NOVA achieves an average of 91.93\% across the four models. In comparison, NEAT and HAT achieve average Top-5 accuracies of 86.29\% and 88.04\%, respectively, representing improvements of 4.04\% and 1.97\% over the prior methods. These results show that NOVA consistently enhances inference performance across multiple models by mitigating the impact of IMC nonlinearities.
\begin{table}[b]
\vspace{-5mm}
\centering
\caption{Comparison of Baseline and NOVA for LeNet5 and ResNet32 on Different In-Memory Accelerators accuracy.}
\vspace{-2mm}
\resizebox{\columnwidth}{!}{%
\begin{tabular}{llcccc}
\toprule
\textbf{Metric} & \textbf{Architecture} & \multicolumn{2}{c}{\textbf{LeNet5 (\%)}} & \multicolumn{2}{c}{\textbf{ResNet32 (\%)}} \\ 
\cmidrule(lr){3-4} \cmidrule(lr){5-6}
 &  & \textbf{Baseline} & \textbf{NOVA} & \textbf{Baseline} & \textbf{NOVA} \\ 
\midrule
\multirow{3}{*}{Top-1} 
& MAC-DO~\cite{MAC-DO} & 96.85 & \textbf{97.76} & 63.88 & \textbf{82.96} \\
& eDRAM-CIM~\cite{eDRAMCIM2021} & 97.81 & \textbf{98.25} & 87.22 & \textbf{87.30} \\
& Analog eDRAM~\cite{ISSCC2021} & 55.35 & \textbf{69.31} & 10.11 & \textbf{82.18} \\
\midrule
\multirow{3}{*}{Top-5} 
& MAC-DO & 99.87 & \textbf{99.90} & 95.60 & \textbf{99.14} \\
& eDRAM-CIM & 99.95 & \textbf{99.96} & 99.39 & \textbf{99.45} \\
& Analog eDRAM & 82.58 & \textbf{93.75} & 50.00 & \textbf{99.04} \\
\bottomrule
\end{tabular}%
}
\label{DifferentAccelerators}
\end{table}


\subsubsection{NOVA Accuracy Improvement Across In-Memory Accelerators}

To evaluate NOVA on different in-memory accelerators, we tested three architectures: MAC-DO~\cite{MAC-DO} (DRAM-based), and eDRAM-CIM~\cite{eDRAMCIM2021} and Analog eDRAM~\cite{ISSCC2021} (eDRAM-based). Analog eDRAM, performing fully analog computation, suffers a significant accuracy drop when a linearly-trained model is used. The results are shown in Table~\ref{DifferentAccelerators}. For example, Top-1 accuracy for LeNet5 and ResNet32 drops to 55.35\% and 10.11\%, respectively. NOVA boosts Top-1 accuracy to 69.31\% for LeNet5 and 82.18\% for ResNet32, representing an 8.12$\times$ improvement for ResNet32. For MAC-DO and eDRAM-CIM, LeNet5 baseline accuracies of 96.85\% and 97.81\% improve to 97.76\% and 98.25\% with NOVA. ResNet32 Top-1 accuracy increases from 63.88\% and 87.22\% to 82.96\% and 87.30\%, respectively. Average Top-5 accuracy also improves from 94.16\% and 81.70\% to 97.87\% and 99.21\%. MobileNetV2 and ViT-tiny results are omitted due to significant drops on these accelerators.
\begin{figure}[t]
\centering
\vspace{0mm}
\includegraphics[width=0.4\textwidth]{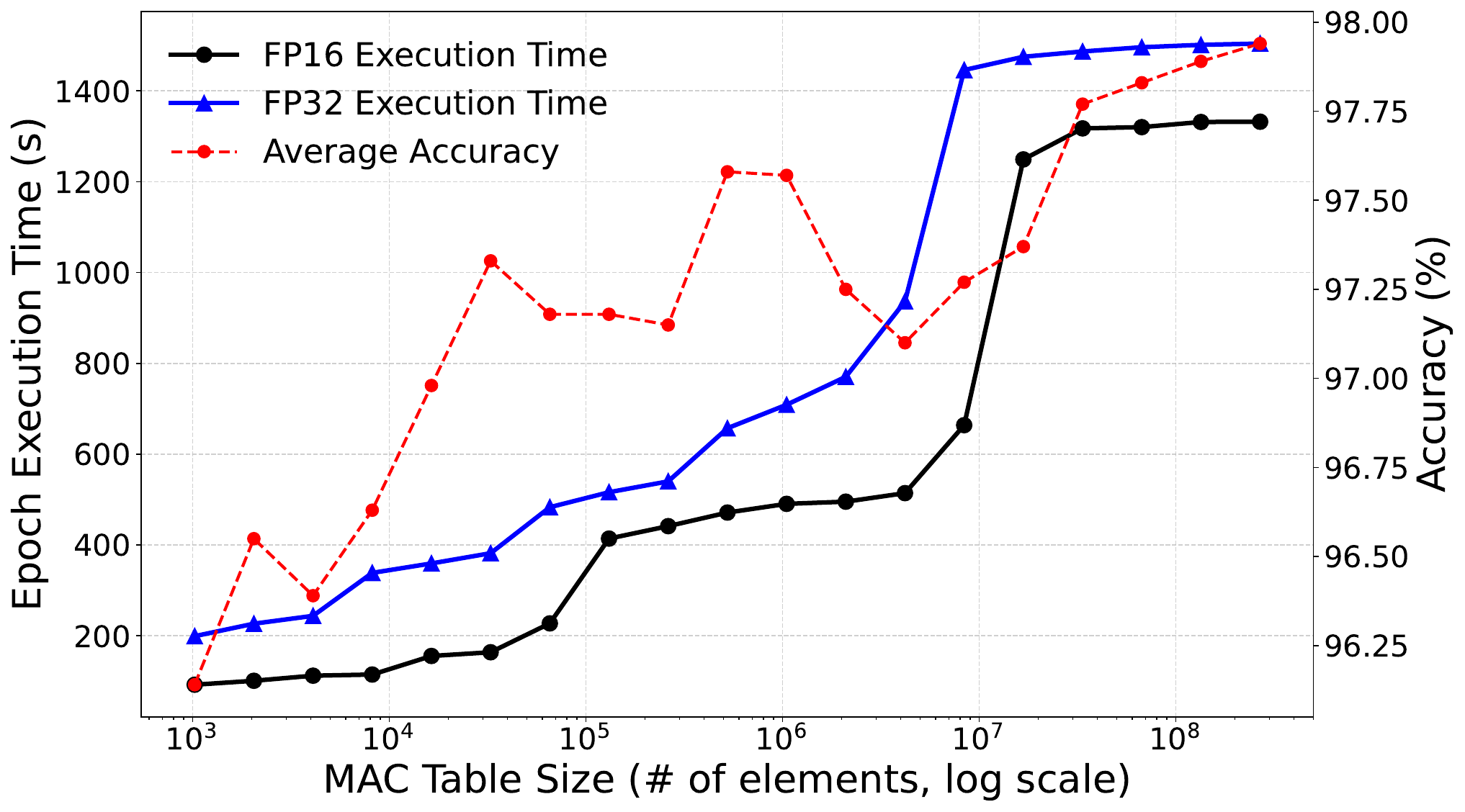}
\vspace{-3mm}
\caption{Fine-tuning LeNet5 execution time versus different table sizes in LUT-based approaches.} 
\label{gpu_latency_accuracy_plot}
\vspace{-7mm}
\end{figure}
\subsubsection{Performance Evaluation}
We evaluate the fine-tuning efficiency of NOVA relative to two reference approaches: (i) a baseline that assumes nonideal analog MAC operations, and (ii) a LUT-based hardware-aware fine-tuning method.

Several prior studies have employed lookup table (LUT)-based approaches for hardware-aware fine-tuning of deep neural networks~\cite{JESTCS2022, Nature2023,DAC2020geniex,sakemi2026harnessing,NATURE2022}. The LUT-based implementation is constructed from extensive circuit-level modeling and characterization. To quantify the computational overhead of such methods, we investigated the impact of LUT size on the execution time of each fine-tuning epoch. As shown in Fig.~\ref{gpu_latency_accuracy_plot}, using a full-size MAC LUT containing approximately 256 million entries requires 1332.2\,s per epoch for LeNet5 with FP16 precision, which further increases to 1504.3\,s with FP32. These results demonstrate that large LUTs introduce substantial computational overhead.

To mitigate the computational cost of the nonlinear operations in NOVA—particularly the expensive exponential and logarithmic functions—we propose NOVA-Lite, an optimized variant that approximates the nonlinear MAC equations using a fourth-degree polynomial. This polynomial approximation eliminates the need for costly transcendental function evaluations while preserving the essential nonlinear behavior captured by the full analytical model. Importantly, NOVA training is applied only as a fine-tuning stage on a pretrained model during the final epochs, making the overall training overhead negligible in many cases since only a few last epochs are performed with NOVA.

\begin{figure}[t]
\centering
\vspace{-1mm}
\includegraphics[width=0.48\textwidth]{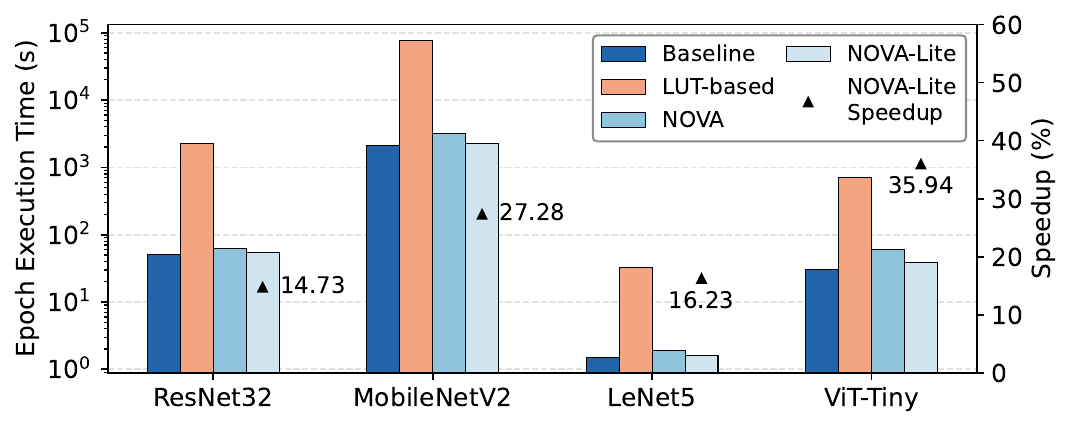}
\vspace{-3mm}
\caption{Fine-tuning execution time per epoch for evaluated models using Baseline, LUT-based, NOVA, and NOVA-Lite implementations. Speedup is reported for NOVA-Lite relative to NOVA.}
\label{fig:epoch_time_formula}
\vspace{-5mm}
\end{figure}

Fig.~\ref{fig:epoch_time_formula} compares the per-epoch fine-tuning time of four representative models across the Baseline, LUT-based, NOVA, and NOVA-Lite implementations. The LUT-based approach incurs severe overhead—reaching 2280.63\,s for ResNet32—primarily due to the required large table sizes. In contrast, NOVA reduces per-epoch execution time to 62.93\,s for the same model. NOVA-Lite achieves even greater efficiency, reducing adaptation time by up to 53.66\,s, corresponding to a 23.4\% average improvement in epoch training time, while maintaining an average accuracy drop of less than 0.3\% relative to the full NOVA implementation.
\section{Related Work}
\label{Sec:Relatedwork}
IMC architectures have emerged as a promising solution to the von Neumann bottleneck by performing analog MAC operations directly within memory arrays. Despite their energy and throughput advantages, the analog nature of these systems introduces nonidealities that degrade computational precision. Prior efforts can be broadly categorized into circuit-, algorithm-, and architecture-level approaches.

At the \textbf{Circuit Level}, prior work improves analog signal fidelity through device- and circuit-level innovations~\cite{DATE2022referencing,AICAS2022cim}. DRAM-based IMC accelerators~\cite{MAC-DO,JETCAS2022,ICEIC2024,10318198,10822871} improve MAC linearity, throughput, and output range using charge-domain computing, weighted-current accumulation, time-domain processing, offset-calibrated sensing, and DAC/CCO-assisted compensation. Similarly, SRAM-, DARAM-, and eDRAM-based CIM macros~\cite{ISSCC2021,TCSII2022,DAC2023,JSSC2024}, together with measurement-driven calibration~\cite{filippeschi2026hardware,tsutsui2026verification}, mitigate analog errors through bitline calibration, common-mode suppression, adaptive ADC scaling, and array-level characterization. However, these techniques rely on additional calibration, assist circuits, and peripheral enhancements, increasing circuit complexity, area, and implementation cost.

At the \textbf{Algorithm Level}, extensive research has investigated hardware-aware training to mitigate analog nonidealities in IMC accelerators. Early stochastic and variation-aware training injects hardware perturbations during optimization to improve robustness to device variations and implementation noise~\cite{ICASSP2019,DATE2019}. More recent quantization- and noise-aware frameworks calibrate training to target-hardware error statistics, including quantization effects, readout noise, and post-deployment compensation~\cite{zhang2024reshape,DAC2020overview,joshi2020accurate,wang2025noiseguard,bommana2026noise}. While effective for statistically modeled errors, these methods generally approximate analog behavior using additive noise or coarse error distributions.

A second line of work incorporates analytical, device-aware, or physics-informed models into training. Representative examples include nonlinearity-aware optimization for 1T-1R crossbars~\cite{TCAD2022}, calibrated AIMC models accounting for device variability, saturation, IR drop, and circuit nonlinearities~\cite{Nature2023}, response-function-based modeling~\cite{wu2026analog}, calibration-driven adaptation~\cite{rasch2024fast}, physics-based device modeling~\cite{sakemi2026harnessing}, update-aware optimization for ReRAM programming disturbances~\cite{choi2026update}, and Lipschitz-constrained optimization~\cite{lipschitz,sakemi2025analog}. Although more accurate than stochastic methods, they still rely on simplified analog models or target specific device behaviors rather than end-to-end interactions among analog MAC operations, peripheral circuitry, accumulation depth, and data-dependent signal propagation.

A third category tightly couples learning to hardware through in-situ training, on-chip learning, or hardware-aware fine-tuning. Examples include analog backpropagation~\cite{SA2024}, on-chip training and inference in ReRAM systems~\cite{falcone2025all}, and hardware-aware fine-tuning for hybrid CIM architectures and large models~\cite{wu2026hardware}. Hardware-aware fine-tuning is particularly attractive because it starts from pretrained models, reduces optimization cost, and adapts only a small subset of parameters for a target IMC substrate.

At the \textbf{Architecture Level}, prior work improves IMC robustness through hybrid analog--digital execution, adaptive precision control, reconfigurable architectures, and software--hardware co-design~\cite{Hcim2025,isaac,puma2019,AICAS2021,fakhry2023review,NeuroSim2020,TCAD2021,yu2025full}. Circuit-aware architectural enhancements, including compact eDRAM-CIM macros~\cite{TCSI2020} and behavioral modeling frameworks such as GENIEx~\cite{DAC2020geniex}, further improve deployment accuracy by accounting for hardware imperfections, while hardware--software co-design strategies jointly optimize neural networks and memristor crossbars~\cite{jiang2025optimizing}. However, these approaches primarily improve system integration and deployment efficiency rather than incorporating analytical analog MAC models into hardware-aware fine-tuning.

\section{Conclusions}
This work proposed NOVA, a hardware-aware training technique for DRAM/eDRAM-based AIMC accelerators. Deploying linearly trained models on highly nonlinear analog accelerators causes significant accuracy degradation. NOVA addresses this challenge by integrating detailed circuit-level simulations into the training process, enabling neural networks to adapt to hardware-specific nonidealities. This offline training approach introduces no model size or inference overhead, preserving runtime efficiency. Experimental results demonstrate that NOVA effectively mitigates accuracy loss, achieving Top-1 improvements of 9.6\% for ResNet32, 20.35\% for MobileNetV2, 3.86\% for LeNet5, and 26.27\% for ViT-tiny compared to a baseline model running on the analog accelerator, while consistently outperforming state-of-the-art methods by 4.17\% on average.

\bibliographystyle{IEEEtran}
\bibliography{refs}

\end{document}